\documentclass{article}
\pdfoutput=1
\usepackage{iclr2027_conference,times}
\usepackage[hyphens]{url}
\usepackage[hidelinks]{hyperref}
\usepackage{graphicx}
\usepackage{natbib}
\usepackage{caption}
\usepackage{booktabs}
\usepackage{longtable}
\usepackage{array}
\usepackage{amsmath}
\usepackage[table]{xcolor}
\definecolor{heat}{HTML}{2E6FD8}
\makeatletter\def\verbatim@font{\ttfamily\footnotesize}\makeatother


\iclrfinalcopy

\title{GASA: A Structured Alignment Benchmark for Text-to-Audio Generation}
\author{Yuan Zhang$^{1}$, Sripathi Sridhar$^{1}$, Amy K.~Hoover$^{1}$, Swen E.~Gaudl$^{2}$, \\
\bf Mark J.~Nelson$^{3}$, Mark Cartwright$^{1}$ \\[4pt]
$^{1}$New Jersey Institute of Technology \enspace $^{2}$University of Gothenburg \enspace $^{3}$American University \\[2pt]
\texttt{yz87@njit.edu}, \texttt{ss645@njit.edu}, \texttt{amy.hoover@gmail.com}, \\
\texttt{swen.gaudl@gmail.com}, \texttt{mark.j.nelson@gmail.com}, \texttt{mc232@njit.edu}}

\begin{document}
\maketitle
\lhead{Preprint}

\begin{abstract}
Text-to-audio generation has advanced faster than the methods used to evaluate it. Models are known to miss parts of a prompt, but prevailing measures judge a generated clip against its prompt as a whole and cannot show which parts are missed or where research should focus. We introduce the Generative Audio Structured Alignment (GASA) benchmark. GASA treats prompt fidelity as structured alignment, organizing the properties of a scene description into 25 fields and judging each field with a large audio-language model. Because such judges may answer from text-only priors without listening, we validate judge probes on real caption-audio pairs against a Gaussian-noise control, keeping for each field the probe whose accuracy depends most on the audio. 
Human raters answering the same probes on generated clips confirm that the judge detects 23 of the 25 fields in generated audio and set the ceiling each field score can attain. 
Using this validated judge, we evaluate 11 models on 2,500 generation prompts (100 per field). Scores vary far more across fields than across models, and every model leaves several fields near the control. 
Source identity is strongest, static acoustic properties weakest, and pitch and timbre are rendered more faithfully as changes than as static levels. GASA pinpoints where each model fails, giving researchers specific targets and a measure of progress toward models that realize every part of a prompt. \url{https://sinc-lab.com/gasa-demo/}
\end{abstract}
\section{Introduction}

Text-to-audio (TTA) generation has progressed rapidly, and recent models can synthesize realistic and semantically rich sound scenes from free-form natural-language prompts. The central question has shifted from whether a generated clip sounds plausible to whether it fully realizes the content the prompt specifies. Evaluation has advanced more slowly, and the most widely used measures judge a clip globally, comparing it against a reference distribution or scoring its overall similarity to the prompt. Even recent audio question-answering and captioning metrics, more sensitive to fine-grained meaning, assess the whole response as a single unit.

Assigning a single score to a generated audio clip does not evaluate which aspects of a prompt a generated clip realizes and which it misses. A clip may contain the sound events named in a prompt, but in the wrong order or with the wrong acoustic character. A global comparison may still rate it highly, since these measures primarily reward the presence of the dominant events. Similarity-based metrics are generally insensitive to such fine-grained differences, unable to separate inverted or attribute-swapped descriptions, e.g., ``a dog barking before thunder'' vs.\ ``thunder before a dog barking'' \citep{Ghosh2024COMPA}. To diagnose prompt alignment at a finer grain, we move the unit of evaluation from the whole prompt to the individual properties it expresses.

We treat this as a problem of structured alignment. To check a single property in an audio clip, we use an audio-language model as the judge: given the clip and a natural-language question about one property, it answers whether the clip supports that property. The same model can answer questions about objects, attributes, timing, and relations between sounds, so one judge covers every property.

This convenience comes with a risk. Audio-language models may lack such capabilities and may also carry strong text-only priors, enabling them to often answer correctly without attending to the audio. Recent work finds they keep much of their accuracy even when the real clip is replaced by noise \citep{Zang2025AreYouReallyListening}. A judge with this weakness cannot be trusted to score generated audio, because a low score might mean the generator failed or might mean the judge never listened. Showing that the judge actually listens and detects such fine-grained properties is therefore a precondition for property-level evaluation.

We address this in three parts: 1) We organize what an audio scene description can express into a hierarchy of 25 fields. 2) We build probes from real caption-audio pairs, where a human-written caption tells us which field values the clip supports, and we score each probe on the real clip and on a Gaussian-noise control. We compare three audio-language judges this way and select the one whose accuracy depends most on the audio across fields. For each field, we then keep the probe format whose accuracy depends most on the audio. 3) Using this validated judge and probe set as the measurement instrument, we introduce the Generative Audio Structured Alignment (GASA) benchmark that scores how well TTA models realize each field of a prompt. We focus on everyday sound scenes and do not cover speech or music.

Applying GASA to eleven TTA models yields a consistent picture: performance varies far more across fields than across models, with even the two strongest models statistically indistinguishable. Across models, sound sources and the dynamics of pitch, timbre, and distance are rendered well, while static acoustic attributes remain low.

\section{Background}
We review how text-to-audio alignment is currently measured, how visual and audio benchmarks have decomposed alignment into separately tested factors, and what is known about the reliability of audio-language models as judges.

Human listening tests are the gold standard for perceptual quality \citep{Liu2023AudioLDM, Kreuk2023AudioGen} but high costs limit their scale and frequency. Furthermore, existing protocols rate text--audio alignment holistically or along a few coarse aspects such as event presence and order \citep{Liao2024BATON, Kanamori2025RELATE}.
Automatic measures scale better but also share this holistic-scoring limitation. Distribution-level metrics such as Fréchet Audio Distance \citep{Kilgour2019FAD} and Kernel Audio Distance \citep{Chung2025KAD} assess audio quality but not prompt fidelity. Per-clip embedding measures such as CLAPScore \citep{Elizalde2023CLAP} evaluate correspondence, but \citet{Ghosh2024COMPA} report that CLAP-based scoring performs near chance when distinguishing event order or attribute--source bindings; so CLAP similarity measures broad relevance but not compositional structure.

A more recent approach reformulates text-to-audio alignment as question answering, a route first developed for image generation \citep{Hu2023TIFA, Lin2024VQAScore}. AQAScore \citep{Kuan2026AQAScore} poses a targeted question about a clip to an audio-language model and reads the probability the model assigns to a `yes' answer. It is more sensitive than embedding similarity scoring and agrees more closely with human judgment, but it still scores the whole description at once. 

A separate judgment for each property instead requires decomposing alignment into individual factors, testing each under a controlled comparison, and reporting a per-factor profile instead of a single score. Such decomposition is more developed in the visual than audio domain. The controlled-pair recipe originates in understanding, where Winoground \citep{Thrush2022Winoground} credits a model only when it matches both members of a caption pair built from the same words in a different order. In generation, COCO-Counterfactuals \citep{Le2023COCOCounterfactuals} pairs images whose captions differ by a single edited element; T2I-CompBench \citep{Huang2023T2ICompBench} splits compositional generation into attribute binding, object relationships, and complex compositions; and T2V-CompBench \citep{Sun2025T2VCompBench} applies the approach to text-to-video.

Audio evaluation has followed a similar but more limited trajectory. PhyAVBench \citep{Xie2025PhyAVBench} builds paired prompts that differ in one physical variable and checks whether the generated sound changes as the physics would predict, but it stays within physical parameters in a text-to-audio-video setting. TTA-Bench \citep{Wang2025TTABench} covers seven dimensions from quality to robustness and toxicity, but its one accuracy dimension asks whether the audio reflects the prompt as a whole. CompA \citep{Ghosh2024COMPA} tests whether an audio-language model can perceive event order and attribute binding, but not whether a generator produced them. ELSA \citep{Suzuki2026ELSA} comes closest to a per-property judgment for TTA models. It splits a prompt into its sound events with a language model, separates the audio sources belonging to each event, scores each event against its phrase in a CLAP embedding space, and reports closer agreement with human ratings than whole-clip similarity. However, its evaluation unit is the event rather than the property: it scores whether a dog's bark is present, not separately whether the bark was loud or nearby, and it does not model event order. Existing benchmarks each address part of the problem, but none decomposes generated audio into the full range of properties a scene can express.

\section{Structuring Sound Scene Descriptions into Fields}

A natural-language description of a sound scene expresses more than which sound events occur. ``A dog barks repeatedly in the distance'' names a source and its action, but it also communicates how the barking unfolds in time and where the source sits relative to the listener. Thus, whether a clip matches this description is not one fact but several, one for each property. We organize the properties a description can express into a hierarchy of 25 fields grouped into seven dimensions (Table~\ref{tab:hierarchy}; definitions in Appendix~\ref{app:fields}). Five dimensions describe a single source, from what produces the sound and how it sounds to when, where, and how it changes over time, and the remaining two describe the scene as a whole, its global attributes and the relations between its sources. These fields are grounded in caption corpus analysis (Appendix~\ref{app:annotation}), the AudioSet ontology \citep{Gemmeke2017AudioSet}, and environmental sound perception research \citep{Gaver1993AuditoryEvent, Guastavino2018EverydaySoundCategorization}.

\begin{table}[t]
\centering
\small
\caption{25-field, 7-dimension hierarchy.}
\label{tab:hierarchy}
\begin{tabular}{@{}l >{\raggedright\arraybackslash}p{0.72\textwidth}@{}}
\toprule
\textbf{Dimension} & \textbf{Fields} \\
\midrule
Source identity & object, action, material, count, human specifics \\
Acoustic attributes & pitch, loudness, timbre \\
Temporal properties & duration, repetition \\
Spatial properties & distance, direction \\
Dynamic properties & loudness dynamics, pitch dynamics, timbre dynamics, distance dynamics, direction dynamics, repetition dynamics \\
Global attributes & acoustic environment, location, emotion, style \\
Inter-source relations & temporal sequence, temporal concurrency, foreground-background \\
\bottomrule
\end{tabular}
\end{table}

To test these properties individually, we decompose audio descriptions into structured representations pairing expressed fields with the supporting text. We use the same representation for both validation captions and benchmark prompts. Qwen2.5-72B-Instruct \citep{Yang2024Qwen25} annotates descriptions against the 25 fields (Figure~\ref{fig:conversion}); rules are in Appendix~\ref{app:annotation} and require explicit textual quotes to extract a property. For example, ``A dog barks repeatedly in the distance'' yields four fields: an object (dog), an action (barking), a repetition pattern (repeated), and a distance (far). For most fields, the value is stated directly by a noun or an adjective, such as ``dog'' or ``distant''. An exception are fields for properties that unfold over time or relate two sounds, which instead surface through cue words: a change in loudness as ``getting louder,'' the order of two events as ``then,'' event overlap as ``while,'' and the relative source prominence as terms like ``in the background.''

\begin{figure}[t]
\centering
\includegraphics[width=1\textwidth]{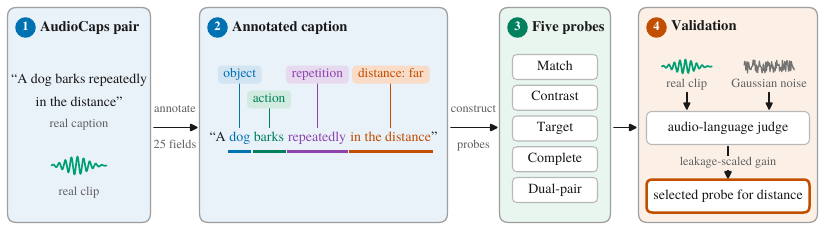}
\caption{Pipeline for constructing and selecting a probe to evaluate a prompt on the distance field.}
\label{fig:conversion}
\end{figure}

\section{Using LALMs to Judge Fine-Grained Alignment}

To evaluate individual scene properties rather than whole captions, we employ large audio-language models (LALMs) as automated judges. Before using an LALM in our benchmark, we first need to establish that its judgments reflect audio listening rather than text-only priors.

\subsection{Constructing Probes to Evaluate Structured Prompts}

We draw caption-audio pairs from AudioCaps \citep{Kim2019AudioCaps}. Each caption was written by a person listening to the clip, so we take the fields it mentions as the target answers. We call this caption the supported caption, and the field being tested the target field. To evaluate whether the judge attends to a specific property rather than relying on prior text biases, we test one field at a time: we change only the target field in the caption, keep the rest fixed, and check whether the judge's answer changes (Figure~\ref{fig:conversion}). We built four formats for this comparison. They differ in which fields they can cover and in the shortcuts they leave open, so validation selects one per field. Some formats ask more than one question per instance, and in that case the answers are scored together as one probe. The four field-level formats and the whole-caption baseline are described below. Appendix~\ref{app:probes} gives the full question templates and poses all five probes for one distance instance (Table~\ref{tab:probeexamples}).

\begin{itemize}
    \item \textbf{\textit{Contrast}:} Pairs the supported caption with one that replaces the target by its opposite (e.g., ``in the distance'' vs.\ ``nearby''), asking which better describes the clip. This isolates fields with clean antonyms, but cannot cover open-class fields like object or action, where replacing one source by another changes many properties of the sound at once.
    
    \item \textbf{\textit{Target}:} Asks directly whether the clip exhibits the target property. Each positive question is paired with a negative counterfactual expecting ``No'' to avoid yes-biased answers.
    
    \item \textbf{\textit{Complete}:} Pairs the supported caption with one that removes the target detail or adds an unstated detail, asking which is more accurate and complete. Add and remove variants are mixed equally, so the supported caption is the longer option half of the time and the shorter option the other half, and a preference for length cancels out. Because it does not need an opposite value, it also covers fields that have none.
    
    \item \textbf{\textit{Dual-pair}:} Poses the same four candidate captions for each of two real clips: the supported caption, the same caption with the target detail removed, the same caption with an added detail, and a caption from another clip. The correct choice shifts with the clip, and the pair is credited only if both answers are right, so a judge that reads only the text fails one of the two by construction. It needs a second suitable clip, so it cannot be built for every field.
    
    \item \textbf{\textit{Match}:} Poses a whole-caption yes/no question pairing the clip with its own caption or an unrelated caption, serving as a non-decomposed reference baseline \citep{Kuan2026AQAScore}.
\end{itemize}

\subsection{Validating Probes}\label{sec:validating}

A probe is informative only when its answers depend on the audio rather than priors or question wording \citep{Zang2025AreYouReallyListening}. We test this by evaluating each probe on both the real audio and a Gaussian noise control, paired with the same caption. Above-chance accuracy on the control indicates answer-format regularities or prior event co-occurrences rather than listening.

Predictions are obtained from the first-token probability assigned to candidate options: Yes/No for binary probes and option letters for multiple-choice formats \citep{Kuan2026AQAScore, Robinson2023MCP}. A probe question is correct when this prediction matches the answer the caption supports. Since probe formats differ in their chance accuracy $R$, the accuracy of answering at random, raw accuracy is not directly comparable across formats. Let $A$ be a probe's accuracy on real audio and $F$ its accuracy under the Gaussian-noise control. We score each probe by its \emph{leakage-scaled gain}, $\text{Gain} \times (1 - \text{Leakage})$, where $\text{Gain} = \max(0, (A - F)/(1 - F))$ measures how much the audio improves accuracy over the control, and $\text{Leakage} = \max(0, (F - R)/(1 - R))$ penalizes a probe that exceeds chance without listening. When the audio does not help, the gain is zero, and when the control already answers everything, the score is zero. Appendix~\ref{app:criterion} states the reasoning behind this criterion, both theoretically and empirically.

To select an LALM judge and an optimal probe format for each field, we score each field-probe combination using three candidates: Qwen2.5-Omni \citep{Xu2025Qwen25Omni}, Qwen3-Omni \citep{Qwen3Omni}, and AudioFlamingo-Next \citep{AFNext}. Qwen3-Omni yielded the highest leakage-scaled gain when averaged across all field-probe combinations (0.517, vs.\ 0.295 for Qwen2.5-Omni and 0.333 for AudioFlamingo-Next) and supplies the top-performing probe for 24 of the 25 fields (validation matrix in Appendix~\ref{app:validation}). We therefore adopt Qwen3-Omni as the judge in the remaining benchmarks. For each field, we retain the probe format that achieves the highest leakage-scaled gain under Qwen3-Omni, while holding out \textit{Match} as a whole-caption baseline.

Table~\ref{tab:benchmark} lists the selected probe for each field alongside its leakage-scaled gain. The three inter-source relation fields demonstrate most clearly the necessity of field-level probing. On temporal sequence, temporal concurrency, and foreground-background, holistic \textit{Match} scores drop to 0.159, 0.019, and 0.108, whereas the selected field-level probes reach 0.645, 0.716, and 0.637, showing that targeted probes are necessary to reliably capture how multiple sounds relate in time or prominence.

\subsection{Agreement with Human Ratings}

To test alignment with human listeners, we evaluate the judge zero-shot on RELATE \citep{Kanamori2025RELATE}, a dataset that pairs AudioCaps captions with the real recording and with clips generated from the caption by several TTA models. Listeners rated each caption-audio pair on overall relevance (REL), event presence (IS), and temporal order (OS). We score each pair with the judge's \textit{Match} probability, without any fitting to RELATE, and measure the Spearman correlation with the mean listener rating on the official test split. As shown in Table~\ref{tab:relate}, this score correlates with the ratings at .480 on relevance, .419 on event presence and .277 on temporal order, above the CLAPScore rows on relevance and presence. ELSA \citep{Suzuki2026ELSA} reports .379 on relevance, but only for the generated clips of this split; on those clips our judge's whole-caption score reaches .469. AQAScore reports .556 with Qwen2.5-Omni-7B as the judge and its own question wording, but its paper does not state which RELATE clips it scored; when we recreated it with the same judge on the full test split, AQAScore had a .467 correlation (Appendix~\ref{app:aqa}).
\begin{table}[t]
\centering
\small
\caption{Spearman correlation with mean listener ratings on RELATE. \dag{} marks results reported in prior work. All other rows are computed by us on this split; ELSA is run with its released code. AQAScore is recomputed by us and differs from the .556 its authors report (Appendix~\ref{app:aqa}).}\label{tab:relate}
\begin{tabular}{@{}l r r r@{}}
\toprule
 & \textbf{REL} ($n$=1,311) & \textbf{IS} ($n$=1,020) & \textbf{OS} ($n$=1,110) \\
\midrule
CLAPScore (LAION-CLAP) & .412 & .381 & .278 \\
CLAPScore (MS-CLAP) & .306 & .272 & .169 \\
Human-CLAP & .463 & .457 & .278 \\
ELSA & .345 & .336 & .240 \\
RELATE predictor\textsuperscript{\dag} & .383 & -- & -- \\
AQAScore & .467 & .404 & .249 \\
\midrule
Ours (\textit{Match}, no fitting) & .480 & .419 & .277 \\
Ours (\textit{Match} + field indicators) & .478 & .410 & .300 \\
Ours (fields + field indicators) & .488 & .433 & .314 \\
Ours (\textit{Match} + fields + field indicators) & .519 & .458 & .316 \\
\bottomrule
\end{tabular}
\end{table}

Beyond the whole-caption comparison, we test whether decomposing alignment into structured fields captures additional information. We annotate each RELATE caption into the 25 fields with the same rules as before, and have the judge answer one question for every field the caption mentions. Each pair then has one judge score per field, plus a mark for each field that says whether the caption mentions it. A random forest fit on RELATE's training split from these scores and marks, restricted to the 23 fields with a measured ceiling (Section~\ref{sec:ceiling}), predicts relevance as well as the whole-caption score does (Table~\ref{tab:relate}). Adding the field scores to \textit{Match} improves the prediction of relevance and event presence significantly (Appendix~\ref{app:relate}), so the fields capture aspects of the ratings that a single whole-caption question misses. On RELATE's temporal-order rating every automatic score is low and the improvement is small, but among our fields the one that contributes most to predicting it is temporal sequence, the field that asks about order, consistent with the validation result that a whole-caption question barely registers event order while a probe aimed at it does.

\section{Generative Audio Structured Alignment Benchmark}\label{sec:benchmark}

To evaluate whether audio generated by a TTA model realizes each field specified in a prompt, we introduce the \textbf{Generative Audio Structured Alignment (GASA)} benchmark. Such an evaluation requires prompts that specify each field explicitly and vary one field at a time while holding the rest of the scene fixed. Existing caption corpora do not meet this requirement. Captions describe recordings that already exist and pairs of captions that differ in a single field almost never occur, and many fields are rarely mentioned at all (Appendix~\ref{app:annotation}). We therefore construct the prompt set ourselves. GASA consists of a controlled prompt suite: 2,500 prompts structured as 1,250 minimal pairs spanning the 25 fields. Each minimal pair keeps the acoustic scene identical except for the field under test. This allows us to isolate whether a generator faithfully conditions on that specific field. Because each prompt is constructed, the content a generated clip should contain is specified in advance, and so is the answer the judge should give when the generator follows its prompt. Instead of reducing model capability to a single numerical score, GASA produces a 25-field alignment profile for each model.

\subsection{Prompt Construction}\label{sec:promptconstructions}

There are 100 prompts (50 minimal pairs) for each of the 25 fields, with three pairing strategies:
\begin{enumerate}
    \item Opposing values (20 fields): Pairs opposite descriptors, such as ``nearby'' vs.\ ``in the distance'' for distance, or ``loud'' vs.\ ``faint'' for loudness.
    \item Sound-sharing sources (2 fields): For open-class fields lacking clean opposites (\textit{object} and \textit{action}), pairs contrast distinct sources that share an acoustic behavior, such as ``bird'' and ``cricket'' for chirping.
    \item Relational permutations (3 fields): Pairs invert the temporal order (\textit{sequence}), simultaneity (\textit{concurrency}), or prominence (\textit{foreground-background}) of two identical events (e.g., ``An engine idles, then revs'' vs.\ ``An engine revs, then idles'').
\end{enumerate}

Candidate values start from the validation study's contrast pairs, on which the judge was already tested, and are extended with data from several sources: frequent values from the corpus frequency table, wording common in other caption corpora but rare in AudioCaps, and language-model proposals used primarily for style descriptors (which are rare in the caption datasets). All candidate pairs were manually vetted under two constraints: the contrast must be audibly distinguishable, and the values must fit the same template slot so swapping them alters only one phrase. Each value pair is rendered with several fixed object--action \textit{anchors} mined from AudioCaps by extracting single-source events from captions (Appendix~\ref{app:values}). Anchors are selected to remain orthogonal to the property under test: for example, ``an engine running'' leaves volume open and anchors \textit{loudness}, while ``a metallic clank'' predetermines \textit{material} and cannot anchor it. The vocabulary covers everyday sound sources and non-speech vocalizations, excluding music and speech.

Prompts are instantiated by fixed templates that ensure minimal-pair identity up to the target value phrase (e.g., ``An engine runs loudly'' vs.\ ``An engine runs faintly''). Templates emulate natural captions to avoid format artifacts \citep{Ronchini2025MindThePrompt}. The resulting suite includes 96 value pairs across 126 anchors, 69 source/action groups, and 150 scenario pairs, yielding 100 prompts per field (2,500 total). We evaluate eleven TTA models spanning latent diffusion, flow matching, autoregressive, and masked-generation designs: TangoFlux \citep{Hung2025TangoFlux}, Tango 2 \citep{Majumder2024Tango2}, EzAudio \citep{Hai2025EzAudio}, AudioX \citep{AudioX2025}, AudioGen \citep{Kreuk2023AudioGen}, MAGNeT \citep{Ziv2024MAGNeT}, AudioLDM 2 \citep{Liu2024AudioLDM2}, Stable Audio Open \citep{Evans2024StableAudioOpen}, MMAudio \citep{Cheng2025MMAudio}, and Stable Audio 3 (SFX and Medium) \citep{Evans2026StableAudio3}. Each model generates one clip per prompt.

\subsection{Scoring}\label{sec:ceiling}

Each generated clip is tested with two probes: the validated field probe from Section~\ref{sec:validating} and the holistic \textit{Match} baseline (adaptation rules in Appendix~\ref{app:probes}). Binary questions are scored by the normalized probability of the target token \citep{Kuan2026AQAScore}, and multiple-choice questions by the probability mass on the target option \citep{Robinson2023MCP}. For \textit{Contrast} and \textit{Dual-pair}, each minimal pair shares a probe whose target answer shifts between clips; we compute a joint pair score as the product of the two clip probabilities, following Winoground's group formulation \citep{Thrush2022Winoground}. To establish a baseline for text-only bias, each question is additionally scored against Gaussian noise, yielding a fixed no-listening floor $F$ shared across all models. Reported scores average over three seeds and permuted option orders (Appendix~\ref{app:aggregation}).

The noise control establishes each field's floor $F$, but a field's achievable score is also limited by the judge. To estimate an empirical ceiling, we had five human raters evaluate 340 clips generated by three top-performing models across all fields, and collected further rounds for the fields with few confirmed units, 554 clips in total (protocol in Appendix~\ref{app:humaneval}). For each field, the ceiling $C$ is the judge's mean score on the human-confirmed clips, taken at the upper end of a bootstrap 95\% interval over units and capped at 1. Most fields yield ceilings near 1, indicating that low model scores stem from TTA generation failures rather than judge failures. However, on \textit{distance} and \textit{location}, the judge scored human-confirmed clips at the level of the noise control (Table~\ref{tab:ceiling}), even though it detects both on real audio. We therefore exclude these two fields as judge-limited and evaluate models on the remaining 23 fields. The five raters are authors; on these fields, a panel of five non-author raters reaches the same decision on .79 of the first-round clips (Appendix~\ref{app:extended}). Table~\ref{tab:benchmark} lists for each field the selected probe's leakage-scaled gain as its judge reliability, the floor $F$, the same probe's score on real recordings that contain the field, and the ceiling $C$; the \textit{Match} row is a raw probability with its own floor.

Because floors and ceilings differ across fields, raw scores are not comparable between fields. Table~\ref{tab:benchmark} therefore reports the normalized gain $(S - F)/(C - F)$, where $S$ is a model's raw score on a field, which rescales every field to the interval between its floor and its ceiling and makes fields directly comparable. The mean normalized gain over the 23 valid fields serves as the global aggregate (Table~\ref{tab:benchmark}), and Figure~\ref{fig:dimensions} averages the normalized gain within each dimension. Appendix~\ref{app:floor} reports the raw scores of all 25 fields, together with aggregates that use the maximum score of 1 in place of the measured ceiling and aggregates weighted by judge reliability.

\begin{table}[t]
\centering
\setlength{\tabcolsep}{2.5pt}
\scriptsize
\caption{Normalized gain $(S - F)/(C - F)$ of the eleven text-to-audio models on the 23 scored fields; three best models per row shaded. The reference columns are raw scores defined in \S\ref{sec:ceiling}, and the \textit{Match} row is a raw probability with its own control; raw scores of all 25 fields are in Table~\ref{tab:rawscores}. SA3, Stable Audio 3; SAO, Stable Audio Open.}
\label{tab:benchmark}
\begin{tabular}{@{}>{\raggedright\arraybackslash}p{0.135\textwidth} l r r r r | r r r r r r r r r r r | r @{}}
\toprule
\multicolumn{1}{@{}c}{\underline{\textbf{Field}}} & \multicolumn{1}{c}{\underline{\textbf{Probe}}} & \multicolumn{4}{c|}{\underline{\textbf{Reference}}} & \multicolumn{11}{c|}{\underline{\textbf{Models}}} & \\
 & & \rotatebox[origin=l]{90}{\textbf{Judge reliability}} & \rotatebox[origin=l]{90}{\textbf{Control}} & \rotatebox[origin=l]{90}{\textbf{Real audio}} & \rotatebox[origin=l]{90}{\textbf{Ceiling}} & \rotatebox[origin=l]{90}{\textbf{EzAudio}} & \rotatebox[origin=l]{90}{\textbf{TangoFlux}} & \rotatebox[origin=l]{90}{\textbf{Tango 2}} & \rotatebox[origin=l]{90}{\textbf{AudioX}} & \rotatebox[origin=l]{90}{\textbf{SA3 SFX}} & \rotatebox[origin=l]{90}{\textbf{SA3 Medium}} & \rotatebox[origin=l]{90}{\textbf{SAO}} & \rotatebox[origin=l]{90}{\textbf{AudioGen}} & \rotatebox[origin=l]{90}{\textbf{MMAudio}} & \rotatebox[origin=l]{90}{\textbf{AudioLDM 2}} & \rotatebox[origin=l]{90}{\textbf{MAGNeT}} & \rotatebox[origin=l]{90}{\textbf{Mean}} \\
\midrule
object & \textit{Dual-pair} & .583 & .005 & .566 & .974 & \cellcolor{heat!20!white}.613 & \cellcolor{heat!48!white}.618 & .551 & .589 & .530 & .508 & .577 & .519 & \cellcolor{heat!80!white}\textbf{.689} & .385 & .401 & .544 \\
action & \textit{Dual-pair} & .498 & .012 & .459 & .987 & .459 & \cellcolor{heat!48!white}.465 & .365 & .385 & \cellcolor{heat!20!white}.463 & .415 & .403 & .352 & \cellcolor{heat!80!white}\textbf{.468} & .354 & .211 & .395 \\
material & \textit{Dual-pair} & .589 & .008 & .534 & .520 & .095 & \cellcolor{heat!48!white}.243 & .130 & .187 & .124 & .189 & \cellcolor{heat!20!white}.235 & .223 & \cellcolor{heat!80!white}\textbf{.341} & .119 & .121 & .182 \\
count & \textit{Complete} & .786 & .557 & .811 & .999 & \cellcolor{heat!80!white}\textbf{.502} & .452 & .410 & \cellcolor{heat!48!white}.467 & .440 & .435 & .394 & .400 & .401 & .442 & \cellcolor{heat!20!white}.467 & .437 \\
human specifics & \textit{Complete} & .893 & .477 & .906 & .999 & .571 & .610 & .602 & .575 & .542 & \cellcolor{heat!20!white}.613 & \cellcolor{heat!80!white}\textbf{.661} & .499 & \cellcolor{heat!48!white}.630 & .577 & .516 & .581 \\
pitch & \textit{Dual-pair} & .621 & .033 & .587 & .757 & \cellcolor{heat!20!white}.269 & .083 & .086 & .202 & .172 & \cellcolor{heat!48!white}.271 & \cellcolor{heat!80!white}\textbf{.301} & .073 & .083 & .179 & .016 & .158 \\
loudness & \textit{Dual-pair} & .655 & .010 & .610 & .440 & \cellcolor{heat!48!white}.266 & \cellcolor{heat!20!white}.223 & .104 & \cellcolor{heat!80!white}\textbf{.276} & .217 & .134 & .175 & .154 & .081 & .127 & .160 & .174 \\
timbre & \textit{Dual-pair} & .669 & .012 & .605 & .509 & \cellcolor{heat!80!white}\textbf{.261} & \cellcolor{heat!20!white}.189 & .107 & \cellcolor{heat!48!white}.257 & .172 & .123 & .144 & .150 & .108 & .088 & .061 & .151 \\
duration & \textit{Dual-pair} & .771 & .015 & .718 & .625 & \cellcolor{heat!80!white}\textbf{.254} & .122 & .063 & \cellcolor{heat!20!white}.170 & .082 & .066 & .048 & .066 & .005 & \cellcolor{heat!48!white}.210 & .031 & .101 \\
repetition & \textit{Complete} & .819 & .598 & .863 & .999 & \cellcolor{heat!80!white}\textbf{.563} & .475 & .482 & \cellcolor{heat!20!white}.526 & \cellcolor{heat!48!white}.529 & .513 & .438 & .448 & .482 & .463 & .267 & .471 \\
direction & \textit{Target} & .492 & .237 & .685 & .696 & .393 & .370 & \cellcolor{heat!20!white}.429 & .416 & .416 & \cellcolor{heat!80!white}\textbf{.519} & \cellcolor{heat!48!white}.495 & .242 & .277 & .312 & .254 & .375 \\
loudness dynamics & \textit{Contrast} & .739 & .130 & .851 & .859 & \cellcolor{heat!80!white}\textbf{.317} & \cellcolor{heat!48!white}.212 & .064 & .059 & .049 & .051 & .056 & .041 & .061 & \cellcolor{heat!20!white}.087 & .053 & .095 \\
pitch dynamics & \textit{Target} & .866 & .011 & .817 & .926 & .369 & \cellcolor{heat!20!white}.468 & .439 & .408 & \cellcolor{heat!48!white}.604 & \cellcolor{heat!80!white}\textbf{.662} & .414 & .364 & .276 & .255 & .464 & .429 \\
timbre dynamics & \textit{Target} & .727 & .213 & .726 & .916 & \cellcolor{heat!48!white}.476 & .428 & \cellcolor{heat!80!white}\textbf{.480} & .392 & .368 & .367 & .318 & .396 & .230 & .285 & \cellcolor{heat!20!white}.443 & .380 \\
distance dynamics & \textit{Target} & .907 & .110 & .907 & .973 & .669 & .682 & \cellcolor{heat!20!white}.727 & .560 & \cellcolor{heat!80!white}\textbf{.764} & \cellcolor{heat!48!white}.755 & .638 & .712 & .402 & .496 & .683 & .644 \\
direction dynamics & \textit{Target} & .921 & .213 & .895 & .989 & .317 & \cellcolor{heat!48!white}.386 & \cellcolor{heat!80!white}\textbf{.389} & .244 & .318 & .230 & .223 & .317 & .237 & .199 & \cellcolor{heat!20!white}.350 & .292 \\
repetition dynamics & \textit{Contrast} & .555 & .135 & .854 & .472 & \cellcolor{heat!80!white}\textbf{.284} & .118 & .020 & \cellcolor{heat!20!white}.206 & .146 & .198 & .085 & .047 & \cellcolor{heat!48!white}.247 & .004 & -.180 & .107 \\
acoustic environment & \textit{Contrast} & .863 & .157 & .906 & .797 & \cellcolor{heat!20!white}.266 & .237 & .230 & .136 & .152 & .226 & \cellcolor{heat!80!white}\textbf{.278} & .121 & \cellcolor{heat!48!white}.276 & .048 & .084 & .187 \\
emotion & \textit{Target} & .862 & .013 & .888 & .975 & .564 & .560 & .561 & \cellcolor{heat!48!white}.585 & \cellcolor{heat!20!white}.583 & \cellcolor{heat!80!white}\textbf{.587} & .465 & .453 & .536 & .552 & .464 & .537 \\
style & \textit{Target} & .652 & .383 & .776 & .979 & .498 & .441 & .410 & .395 & .502 & .529 & .538 & .431 & \cellcolor{heat!20!white}.554 & \cellcolor{heat!80!white}\textbf{.652} & \cellcolor{heat!48!white}.559 & .501 \\
temporal sequence & \textit{Target} & .645 & .030 & .787 & .999 & \cellcolor{heat!20!white}.734 & \cellcolor{heat!80!white}\textbf{.965} & \cellcolor{heat!48!white}.760 & .437 & .312 & .270 & .291 & .592 & .290 & .275 & .477 & .491 \\
temporal concurrency & \textit{Contrast} & .716 & .123 & .776 & .873 & \cellcolor{heat!20!white}.268 & \cellcolor{heat!80!white}\textbf{.445} & \cellcolor{heat!48!white}.353 & .203 & .045 & .069 & .067 & .145 & .047 & .038 & .136 & .165 \\
foreground / background & \textit{Contrast} & .637 & .154 & .798 & .645 & .217 & \cellcolor{heat!80!white}\textbf{.276} & .107 & .039 & .020 & .161 & \cellcolor{heat!20!white}.232 & .146 & .209 & \cellcolor{heat!48!white}.241 & .003 & .150 \\
\midrule
\multicolumn{4}{@{}l}{\textit{Mean normalized gain (23 fields)}} & -- &  & \cellcolor{heat!80!white}\textbf{.401} & \cellcolor{heat!48!white}.394 & .342 & .335 & .328 & \cellcolor{heat!20!white}.343 & .325 & .300 & .301 & .278 & .263 &  \\
\midrule
\multicolumn{3}{@{}l}{\textit{Match} (raw probability, all prompts)} & .048 & -- & -- & \cellcolor{heat!80!white}\textbf{.840} & \cellcolor{heat!48!white}.811 & \cellcolor{heat!20!white}.777 & .773 & .742 & .713 & .729 & .738 & .702 & .680 & .724 & \\
\bottomrule
\end{tabular}
\normalsize
\includegraphics[width=\textwidth]{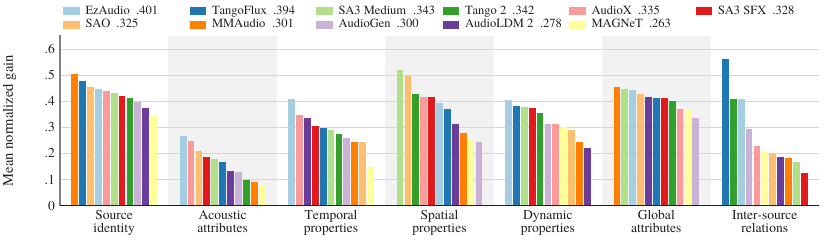}
\captionof{figure}{Normalized gain averaged over the fields of each dimension (distance and location left out); the number after each model is its 23-field average from Table~\ref{tab:benchmark}.}
\label{fig:dimensions}
\end{table}

\subsection{GASA Benchmark Results}\label{sec:results}

On \textit{Match}, the non-decomposed baseline, EzAudio and TangoFlux lead at .840 and .811 against a control of .048, and the same two models sit at or near the top of most field rows, the decomposed metrics. A close middle group runs from Tango 2 at .777 down to AudioLDM 2 at .680. Under the normalized gain, EzAudio at .401 and TangoFlux at .394 lead. Bootstrap confidence intervals over prompts (Appendix~\ref{app:aggregation}) separate this ordering at most points but not at the top: the EzAudio-TangoFlux gap is +.007 with a 95\% interval of {[}-.015, +.027{]}, so the two leaders are statistically indistinguishable. Figure~\ref{fig:dimensions} shows the same scores aggregated to the seven dimensions.

Spread across fields is much larger than spread across models. At the strong end, temporal sequence, distance dynamics, object, human specifics, pitch dynamics, style, and emotion reach .59 to .96 normalized gain for their best models, peaking with TangoFlux on temporal sequence (.965). At the weak end, duration, loudness, loudness dynamics, repetition dynamics, pitch, and timbre reach on average only about an eighth of their detectable range, indicating that current models do not reliably express these properties. Averaged over the models, source identity and the global attributes are the two strongest dimensions and static acoustic attributes by far the weakest; pitch and timbre are expressed far more reliably as changes than as static attributes. Among the relations, temporal sequence stands out while concurrency and foreground-background remain low.

Across the eleven models, the CLAP similarity between a prompt and its generated clip correlates with the benchmark aggregate at only .26 (Spearman), and Stable Audio Open, which obtains the highest CLAP score on its own outputs, ranks seventh on the benchmark (Appendix~\ref{app:clap}). Appendix~\ref{app:examples} shows example clips in which the named sources and events are heard but their order, number or overlap is not as stated, with the scores that CLAP, \textit{Match} and the field question give them.

\section{Discussion}

\paragraph{No model leads everywhere, and newer is not always better.} 
The two strongest models, EzAudio and TangoFlux, are statistically indistinguishable on the primary aggregate, and neither leads consistently across fields (EzAudio is ahead on thirteen of the 23 fields, TangoFlux on ten). Newer models are not consistently better. Stable Audio 3 improves little on Stable Audio Open in the aggregate (.328 for SFX and .343 for Medium, against .325) but has a different profile, stronger on most dynamic attributes and weaker on static pitch and human specifics, so a similar total can hide different strengths; TangoFlux, although ahead of Tango 2 in the aggregate, trails it on seven fields. These differences between models are invisible to embedding similarity (\S\ref{sec:results}), the most common automatic measure of prompt alignment. Because CLAP is largely insensitive to event order and attribute binding \citep{Ghosh2024COMPA}, a high similarity score is compatible with a clip that realizes only part of its prompt, which is precisely the distinction the benchmark is designed to measure.

\paragraph{Models render sounding objects better than actions.} The best object scores exceed .6, while no model reaches .5 on action. One likely cause is that sources and typical behaviors frequently co-occur in captions, so a model may learn them as a unit; for example, 69\% of AudioCaps captions mentioning a dog say it barks. The ontology also files some actions under a generic source, idling and revving under Engine rather than Car \citep{Gemmeke2017AudioSet}, so a clip can carry the action label without one for the vehicle, and fewer examples tie the two together. Both effects make the object contrast easy and the action contrast hard: swapping bird for cricket also swaps their usual sounds, whereas swapping bark for whimper asks the dog for a sound that its captions rarely give it.%

\paragraph{Models realize event order far better than concurrency or prominence.} Audio-language models are reported to reason poorly over the relations between sound sources \citep{Ghosh2024COMPA, Kuan2025ALMHear}. Our validation shows the same weakness for a whole-caption question, but a probe aimed at the relation recovers it (\S\ref{sec:validating}), and the human evaluation confirms that the judge detects all three relations on generated clips, order most sharply and foreground-background least (Table~\ref{tab:ceiling}). The generation results are split. Temporal sequence carries the highest score in the benchmark, while temporal concurrency and foreground-background fall well below it for every model. Training recipes explain part of the split: the two models closest to TangoFlux on temporal sequence explicitly supervise event order, Tango 2 by optimizing preferences over order-rewritten captions \citep{Majumder2024Tango2} and EzAudio by training on timestamped captions \citep{Hai2025EzAudio}, whereas the models that score lowest on this field do not train on order. TangoFlux's own lead (.965 against EzAudio's .734) is surprising, because nothing in its training targets event order: its preference optimization ranks candidate clips by CLAP similarity to the prompt \citep{Hung2025TangoFlux}, a signal that is largely invariant to event order \citep{Ghosh2024COMPA}. A plausible source is its final training stages, which fine-tune on AudioCaps and draw the preference-optimization prompts from AudioCaps captions \citep{Hung2025TangoFlux}; in that corpus, temporal sequence is the most frequently marked field after object and action (27.7\%, Table~\ref{tab:coverage}).
Among the models that score lowest on this field, the Stable Audio models build their prompts from file metadata \citep{Evans2024StableAudioOpen, Evans2026StableAudio3}, MMAudio learns timing from video rather than from text \citep{Cheng2025MMAudio}, and AudioLDM 2 notes that CLAP conditioning loses temporal information and adds a FLAN-T5 encoder to compensate \citep{Liu2024AudioLDM2}. Concurrency has received less direct supervision: AudioGen mixes pairs of training clips at random offsets \citep{Kreuk2023AudioGen}, yet its concurrency score does not stand out, and Stable Audio Open's authors report that their model sometimes omits one of the sounds in prompts that join events with connectors \citep{Evans2024StableAudioOpen}. We suspect the difference lies in what each relation asks of the generator: an order can be realized by producing two events one after the other, whereas concurrency and foreground-background require two events to be audible at once at a controlled balance, which sequential placement does not provide.

\paragraph{Models render pitch and timbre better dynamically than statically and render loudness poorly for both.} A likely reason is that a static value needs an external reference and a change does not. Repetition, a static field that scores far above its dynamic counterpart, needs no reference either. Loudness is the exception: its static field stays low for every model, as does its dynamic field for all but EzAudio and TangoFlux. Training data explains part of this: loudness is marked in only 12.7\% of AudioCaps captions (and only with relative terms) while pitch and timbre are marked in under 5.0\% (Appendix~\ref{app:annotation}). None of the models takes loudness or pitch as an input; the only acoustic quantities any take as input are duration and timing \citep{Hung2025TangoFlux, Evans2024StableAudioOpen}.
On the output side, previous work found generated audio varies less in loudness and timbre than real recordings \citep{Morse2025ExpressiveRange}.

\paragraph{Takeaways for model development.} Current models demonstrate reliable control over sound sources, event order, and temporal variations in acoustic properties, including pitch, timbre, and perceived distance. However, this control does not extend consistently to absolute acoustic parameters, such as loudness, pitch, and duration, when no reference is available in the clip. Models also struggle to maintain a specified balance between simultaneously occurring sounds. This pattern aligns with the supervision the models receive during training. Event order is the only one of these properties for which some models are supervised directly, through preference optimization over order-swapped captions \citep{Majumder2024Tango2} or training on timestamped captions \citep{Hai2025EzAudio}, and it is also the property on which the leading models score highest. Absolute loudness and pitch are not provided as conditions to any of the models, and captions express them only in relative terms. Concurrency has received no supervision beyond the mixing of training clips \citep{Kreuk2023AudioGen}, which yields no visible gain on the corresponding field, and the authors of Stable Audio Open report that their model sometimes omits one of two co-occurring sounds \citep{Evans2024StableAudioOpen}, suggesting that simultaneity is not acquired without a signal that targets it. Where such a signal has been provided, the property has become controllable. AudioComposer specifies the pitch and energy category of each event in the prompt \citep{Wang2024AudioComposer}, and Sketch2Sound conditions generation on loudness, brightness, and pitch curves \citep{FloresGarcia2024Sketch2Sound}. The validated probes offer a signal of this kind for every field. \citet{Kuan2026ALLMFeedback} improve the instruction following of TangoFlux with preference pairs derived from an audio-language model's judgments of event presence and order, and the probes validated here extend such judgments to 23 fields.

\section{Limitations}

All of the validation data are drawn from AudioCaps, whose field distribution is highly uneven, and because there are not established, publicly released datasets of real user prompts, our 25-field hierarchy draws on several caption corpora together with established audio taxonomies and perception research. However, captions are not the same as prompts, and thus our dataset may not cover the full range of properties prompts specify. The fields also do not cover adverbs and adverbial phrases that modify an action, such as how fast or how forcefully it is performed; these action modifiers could be added as fields. The probes also tie every attribute to the main source of a prompt. A prompt describes one source, or two sources in a stated relation, and each attribute question is about that main source, so the benchmark does not test whether a model gives the right attribute to the right source when two sources have different attributes. Future work could identify missing dimensions from real prompts and bring both them and cross-source binding under the same field-level treatment.

Our primary evaluation uses Qwen3-Omni, although rescoring with two other judges yields largely unchanged model rankings (Appendix~\ref{app:judges}). The judge also tends to be overly confident: its scores for a clip are usually either very high or very low. The human evaluation of \S\ref{sec:ceiling} anchors the judge's ceiling on generated clips, but it uses five raters and ten to 32 units per field from three top-ranked models, so a ceiling may have a wide interval on the fields with few confirmed units, leaving unverified how the judge handles synthesis artifacts from weaker models. It also shows that on two fields, distance and location, the judge cannot detect the property on generated clips although it does on real recordings. Their raw scores (Table~\ref{tab:rawscores}) measure the judge rather than the generators, and a judge that hears spatial properties in synthetic audio is needed before the benchmark can score them. Finally, the structured representations depend on the language model that annotated them; while constrained by explicit-evidence extraction (Appendix~\ref{app:annotation}), reliability remains bounded by the underlying model.

\section{Conclusion}

This paper recasts text-to-audio alignment from a single global property into a structured one that holds or fails separately for each field a prompt specifies. We organized the properties a scene description can express into 25 fields, built probes for each field from real caption-audio pairs, validated them under real audio and under a Gaussian-noise control, and selected Qwen3-Omni from a comparison of three audio-language judges. The resulting judge and probe suite underpin the Generative Audio Structured Alignment Benchmark, which evaluates eleven current text-to-audio models on controlled minimal-pair prompts and shows how far structured alignment remains from solved: even the leaders realize only part of what their prompts specify, and scores differ far more between fields than between models. The per-field profile it reports for each model shows where the generated audio follows the prompt and where it departs from it, a distinction that a single alignment score cannot draw.

\section{AI use statement}
We used generative AI tools to generate synthetic data (Qwen2.5-72B-Instruct annotates captions and prompts against the field hierarchy, and a language model proposed candidate prompt values, which we checked by hand). We did not use generative AI tools to develop conceptual frameworks, propose or refine hypotheses, or interpret results, and formulating or proving mathematical claims, translation, and qualitative analysis are not applicable to this work. Additionally, we used generative AI tools to edit code, create scientific figures, edit the paper for grammar and readability, and review it for unclear statements. We have reviewed all AI-assisted work: AI-assisted code was tested by the authors, and all text was revised by the authors. We take responsibility for the final content of this work, including text, claims or artifacts produced with the aid of generative AI.

\section{Reproducibility statement}
All eleven text-to-audio models, the three LALM judges (Qwen3-Omni, Qwen2.5-Omni, AudioFlamingo-Next), and the annotation model (Qwen2.5-72B-Instruct) are open models used with their released weights. The caption-audio pairs of the validation study and the anchors of the benchmark prompts come from AudioCaps, and the human-rating comparison uses the public RELATE dataset. The field hierarchy, annotation rules, probe formats and judge prompts, value and anchor tables, aggregation protocol, and human evaluation protocol are given in Appendices~\ref{app:fields}--\ref{app:humaneval}. The benchmark prompts, the judge questions, the generation, scoring, and aggregation code, and the result tables of all eleven models are available at \url{https://github.com/sinc-laboratory/gasa-benchmark}.

\bibliographystyle{iclr2027_conference}
\bibliography{references}

\appendix
\numberwithin{table}{section}
\numberwithin{figure}{section}
\section*{Appendix}

\section{Full Field Hierarchy}\label{app:fields}

This appendix gives the operational definition of each of the 25 fields. A field is marked present only when the text contains explicit wording for it. Table~\ref{tab:fieldexamples} gives the definition and an example caption for each field, with the wording that expresses the field in bold.

{
\footnotesize
\setlength{\tabcolsep}{3pt}
\begin{longtable}{@{}>{\raggedright\arraybackslash}p{0.145\textwidth} >{\raggedright\arraybackslash}p{0.15\textwidth} >{\raggedright\arraybackslash}p{0.38\textwidth} >{\raggedright\arraybackslash}p{0.28\textwidth}@{}}
\caption{Definition and example caption for each field. The wording that expresses the field is in bold.}\label{tab:fieldexamples}\\
\toprule
\textbf{Dimension} & \textbf{Field} & \textbf{Definition} & \textbf{Example} \\
\midrule
\endfirsthead
\toprule
\textbf{Dimension} & \textbf{Field} & \textbf{Definition} & \textbf{Example} \\
\midrule
\endhead
Source identity & object & The physical entity producing the sound. Marked when the text names an identifiable source, such as ``dog'' in ``a dog barking,'' not for generic wording such as ``a sound is heard.'' & A \textbf{woman} is speaking while dishes clatter. \\*
 & action & The physical action producing the sound. Marked when the text contains a verb or event noun for sound-producing activity, such as barking, knocking, or pouring. & Someone \textbf{knocks} on a wooden door. \\*
 & material & The material of the sounding body. Marked only when a material or surface type is named, such as wooden, metal, or glass. & Rain hits a \textbf{metal} roof during a storm. \\*
 & count & The number or quantity of sound-producing entities. Marked for numbers and quantity words such as two, several, or flock, not for a bare article such as ``a.'' & \textbf{Two} dogs bark near a fence. \\*
 & human specifics & Demographic or physiological attributes of a human source, such as woman, child, or elderly man. Generic person references are not marked. & A \textbf{child} laughs while adults talk nearby. \\
\midrule
Acoustic attributes & pitch & Explicit frequency-height descriptors such as high-pitched, deep, or low. & A \textbf{high-pitched} siren approaches from the distance. \\*
 & loudness & Explicit static volume descriptors such as loud, faint, or soft. Changes such as getting louder are marked under loudness dynamics. & A \textbf{faint} voice speaks under traffic noise. \\*
 & timbre & Spectral or tonal character beyond pitch and loudness, such as harsh, muffled, bright, or raspy. & A \textbf{muffled} voice comes from behind a closed door. \\
\midrule
Temporal properties & duration & Explicit length or persistence of a sound event, such as brief, sustained, or long. & A \textbf{brief} horn sounds before the engine starts. \\*
 & repetition & Explicit repetitive pattern, rhythm, or pacing, such as rhythmic, intermittent, repeated, or fast tapping. & \textbf{Repeated} tapping continues beside running water. \\
\midrule
Spatial properties & distance & Explicit proximity between source and listener, such as distant, nearby, or far away. & \textbf{Distant} thunder rolls as rain falls. \\*
 & direction & Explicit directional position relative to the listener, such as left, overhead, or behind. & A voice comes from \textbf{below} as music plays. \\
\midrule
Dynamic properties & loudness dynamics & Volume changing over time, such as gradually getting louder, fading out, or dying down. & A siren approaches, \textbf{becoming louder}. \\*
 & pitch dynamics & Pitch changing over time, such as a rising pitch or a descending whistle. & A whistle shifts into a \textbf{rising pitch}. \\*
 & timbre dynamics & Timbral quality changing over time, such as a sound becoming more muffled. & The voice \textbf{becomes more muffled} as the door closes. \\*
 & distance dynamics & Distance changing over time, such as approaching, receding, or fading into the distance. & A car \textbf{approaches} with its engine growing clearer. \\*
 & direction dynamics & Direction changing over time, such as moving from left to right. & A bird flies \textbf{from left to right} overhead. \\*
 & repetition dynamics & Repetition rate or pattern changing over time, such as accelerating footsteps or increasingly irregular knocking. & Footsteps \textbf{gradually get faster} in the hallway. \\
\midrule
Global attributes & acoustic environment & The acoustic space that shapes reverberation or echo, such as a cathedral, bathroom, open field, or outdoors. & Voices \textbf{echo in a large hall}. \\*
 & location & The real-world setting or place of the scene, such as a busy street, forest, or construction site. & Cars honk on a \textbf{busy street}. \\*
 & emotion & An explicit emotional or mood descriptor of the scene, such as eerie, cheerful, tense, or calm. & An \textbf{eerie} atmosphere surrounds the distant bells. \\*
 & style & An explicit aesthetic style, genre, or production descriptor, such as cinematic, 8-bit, or retro. & An \textbf{8-bit} melody plays over arcade sounds. \\
\midrule
Inter-source relations & temporal sequence & Explicit ordering of events, such as one sound followed by another or one event occurring after another. & A dog barks, \textbf{then} a bell rings. \\*
 & temporal concurrency & Explicit simultaneity, such as one sound occurring while another happens or one sound accompanying another. & A woman talks \textbf{while} water pours. \\*
 & foreground-background & Explicit prominence relation between sources, such as one sound in the foreground and another in the background. & A man speaks with traffic in the \textbf{background}. \\
\bottomrule
\end{longtable}
}

\section{Annotation and Coverage}\label{app:annotation}

\subsection*{Annotation Rules}

The 25-field annotation is performed by Qwen2.5-72B-Instruct \citep{Yang2024Qwen25}, served with vLLM \citep{Kwon2023vLLM} and guided JSON decoding. Each response contains a short reasoning string followed by one boolean per field. The reasoning string is required to quote the wording that triggered each marked field, which makes the annotation auditable.

The annotation rules enforce four constraints:

\begin{enumerate}
\def\labelenumi{\arabic{enumi}.}
\item
  A field is marked only when the text contains words that directly express it.
\item
  World knowledge must not fill in unstated fields.
\item
  Logical implication is not treated as field presence.
\item
  Every marked field must be backed by quoted evidence.
\end{enumerate}

Five fixed validation captions serve as a self-test of these rules:

\begin{itemize}
\item
  ``A woman talks nearby as water pours'' marks object, action, distance, and temporal concurrency, but not loudness, timbre, or acoustic environment.
\item
  ``A loud explosion followed by debris falling on metal'' marks object, action, loudness, material, and temporal sequence, but not loudness dynamics from ``explosion'' alone.
\item
  ``A dog barking'' marks object and action only.
\item
  ``Rhythmic ticking of a clock in a quiet library, gradually getting faster'' marks object, action, repetition, loudness, location, and repetition dynamics.
\item
  ``A high-pitched siren approaching from the distance, becoming louder'' marks object, pitch, distance, distance dynamics, and loudness dynamics, but not pitch dynamics.
\end{itemize}

\subsection*{Bottom-Up Taxonomy Development}

Before the 25-field hierarchy was fixed, a bottom-up pass derived an 18-field list from caption corpora. The list grouped properties into objects and actions, acoustic features, spatial properties, temporal properties, and scene-level attributes. That pass already showed the distributional pattern motivating the final hierarchy: source identity and action are frequent, while many acoustic, dynamic, and relational properties are rare. The 25-field hierarchy consolidated this evidence with audio taxonomies and compositional benchmark factors, splitting dynamic change into per-attribute fields, separating inter-source relations, and tightening all definitions to the explicit-evidence standard.

\subsection*{Per-Dataset Field Coverage}

The following table reports the number and percentage of captions in which each field is marked present under the 25-field rules, across AudioCaps \citep{Kim2019AudioCaps}, Clotho \citep{Drossos2020Clotho}, WavCaps \citep{Mei2024WavCaps}, RELATE \citep{Kanamori2025RELATE}, and BRACE \citep{Guo2025BRACE}.

{
\footnotesize
\setlength{\tabcolsep}{2pt}
\begin{longtable}{@{}l r r r r r r@{}}
\caption{Per-dataset field coverage. Each cell gives the number of captions in which the field is marked present under the 25-field annotation rules, with the within-corpus percentage in parentheses.}\label{tab:coverage}\\
\toprule
\textbf{Field} & \textbf{AudioCaps} & \textbf{Clotho} & \textbf{WavCaps} & \textbf{RELATE} & \textbf{BRACE} & \textbf{Total} \\
 & {\scriptsize 57,188} & {\scriptsize 29,645} & {\scriptsize 16,196} & {\scriptsize 1,927} & {\scriptsize 2,841} & {\scriptsize 107,797} \\
\midrule
\endfirsthead
\toprule
\textbf{Field} & \textbf{AudioCaps} & \textbf{Clotho} & \textbf{WavCaps} & \textbf{RELATE} & \textbf{BRACE} & \textbf{Total} \\
 & {\scriptsize 57,188} & {\scriptsize 29,645} & {\scriptsize 16,196} & {\scriptsize 1,927} & {\scriptsize 2,841} & {\scriptsize 107,797} \\
\midrule
\endhead
object & 53,871 (94.2) & 28,333 (95.6) & 14,970 (92.4) & 1,847 (95.8) & 2,711 (95.4) & 101,732 (94.4) \\
action & 54,921 (96.0) & 28,522 (96.2) & 13,698 (84.6) & 1,868 (96.9) & 2,733 (96.2) & 101,742 (94.4) \\
temporal sequence & 15,819 (27.7) & 4,937 (16.7) & 641 (4.0) & 991 (51.4) & 727 (25.6) & 23,115 (21.4) \\
temporal concurrency & 11,690 (20.4) & 6,237 (21.0) & 2,222 (13.7) & 375 (19.5) & 686 (24.1) & 21,210 (19.7) \\
human specifics & 13,037 (22.8) & 2,097 (7.1) & 1,644 (10.2) & 458 (23.8) & 396 (13.9) & 17,632 (16.4) \\
\addlinespace
loudness & 7,255 (12.7) & 3,620 (12.2) & 243 (1.5) & 231 (12.0) & 302 (10.6) & 11,651 (10.8) \\
foreground-background & 5,431 (9.5) & 3,833 (12.9) & 1,804 (11.1) & 222 (11.5) & 319 (11.2) & 11,609 (10.8) \\
repetition & 4,880 (8.5) & 5,511 (18.6) & 626 (3.9) & 146 (7.6) & 373 (13.1) & 11,536 (10.7) \\
count & 4,866 (8.5) & 3,124 (10.5) & 630 (3.9) & 191 (9.9) & 296 (10.4) & 9,107 (8.4) \\
material & 2,813 (4.9) & 4,764 (16.1) & 750 (4.6) & 177 (9.2) & 344 (12.1) & 8,848 (8.2) \\
\addlinespace
location & 964 (1.7) & 4,287 (14.5) & 1,747 (10.8) & 20 (1.0) & 285 (10.0) & 7,303 (6.8) \\
distance & 4,478 (7.8) & 1,763 (5.9) & 597 (3.7) & 147 (7.6) & 205 (7.2) & 7,190 (6.7) \\
timbre & 2,825 (4.9) & 2,178 (7.3) & 574 (3.5) & 96 (5.0) & 174 (6.1) & 5,847 (5.4) \\
loudness dynamics & 1,352 (2.4) & 1,689 (5.7) & 66 (0.4) & 60 (3.1) & 134 (4.7) & 3,301 (3.1) \\
distance dynamics & 1,486 (2.6) & 1,189 (4.0) & 198 (1.2) & 50 (2.6) & 119 (4.2) & 3,042 (2.8) \\
\addlinespace
acoustic environment & 607 (1.1) & 1,411 (4.8) & 530 (3.3) & 24 (1.2) & 98 (3.4) & 2,670 (2.5) \\
duration & 1,499 (2.6) & 709 (2.4) & 97 (0.6) & 49 (2.5) & 69 (2.4) & 2,423 (2.2) \\
pitch & 1,141 (2.0) & 597 (2.0) & 122 (0.8) & 36 (1.9) & 44 (1.5) & 1,940 (1.8) \\
repetition dynamics & 528 (0.9) & 913 (3.1) & 74 (0.5) & 15 (0.8) & 57 (2.0) & 1,587 (1.5) \\
direction & 419 (0.7) & 832 (2.8) & 173 (1.1) & 9 (0.5) & 29 (1.0) & 1,462 (1.4) \\
\addlinespace
emotion & 346 (0.6) & 271 (0.9) & 214 (1.3) & 14 (0.7) & 18 (0.6) & 863 (0.8) \\
direction dynamics & 238 (0.4) & 353 (1.2) & 64 (0.4) & 7 (0.4) & 27 (1.0) & 689 (0.6) \\
style & 165 (0.3) & 186 (0.6) & 265 (1.6) & 11 (0.6) & 9 (0.3) & 636 (0.6) \\
pitch dynamics & 111 (0.2) & 276 (0.9) & 26 (0.2) & 4 (0.2) & 15 (0.5) & 432 (0.4) \\
timbre dynamics & 60 (0.1) & 114 (0.4) & 29 (0.2) & 5 (0.3) & 6 (0.2) & 214 (0.2) \\
\bottomrule
\end{longtable}
}

\subsection*{Coverage of Caption Wording}

The most direct test of whether the taxonomy is complete is to examine how much of human-authored captions fits into it. We drew 2,000 captions at random from each of AudioCaps and Clotho and annotated them with the 25 fields using the annotation model above, Qwen2.5-72B-Instruct, which quotes, for each field it marks, the words of the caption associated with it. After removing words that do not provide information, such as \emph{a}, \emph{the}, and \emph{and}, we counted how many belong to one of the 25 fields. In AudioCaps, 99\% of these words belong to one of the 25 fields, and in Clotho, 96\%. The remaining 1\% and 4\% do not belong to any field. The remaining words mainly fall into three categories: 1) adverbs and adverbial phrases that modify the action, i.e., how it unfolds in time (e.g., ``throughout'', ``until it stops'') or how fast or how forcefully (e.g., ``at high speed'', ``blowing hard''), 2) words that describe relations among several sources (e.g., ``different kinds of birds'', ``each other''), and 3) context unrelated to the sound itself, such as the time of day or what is being said. As noted in the Limitations section, a prompt in this benchmark describes one source, or two sources in a stated relation, so relations among several sources are left to future work. These action modifiers are properties that could also be added as fields in future work.

\section{Validation Matrix}\label{app:validation}

This appendix reports the validation matrix behind the judge comparison of Section~\ref{sec:validating}, every combination of a field with one of the five probes of Appendix~\ref{app:probes} for each of the three judges. Each cell gives the leakage-scaled gain defined in Section~\ref{sec:validating}; chance accuracy $R$ is $1/2$ for the two-option probes and $1/16$ for the \textit{Dual-pair}, which requires two correct four-option choices. Cell sample sizes are identical across the judges because the same probe questions were scored by all three, so they are shown once, in the Qwen3-Omni table. A dash marks a combination that cannot be constructed. The averages in Section~\ref{sec:validating} are taken over all 221 combinations scored for each judge. These also include four multiple-choice formats posed for a single clip, with three to six options, which served validation as diagnostics only and were not candidates for selection, so they are not shown here; over the 122 combinations shown, the averages are .536 for Qwen3-Omni, .330 for Qwen2.5-Omni, and .392 for AudioFlamingo-Next.

We also conducted a split-half check to address the issue that selecting each field's probe using the same validation data that scores it can overstate the probe's gain. Our check showed that selecting on half of the items and scoring on the held-out half lowered the mean selected gain by only .058. In addition, the same probe was selected in at least 75\% of the splits across 16 of the 25 fields. The number of probe questions reflects each field's natural occurrence in AudioCaps, ranging from 26 for rare attributes like timbre dynamics to several hundred for common fields.

{
\footnotesize
\begin{longtable}{@{}l r r r r r@{}}
\caption{Leakage-scaled gain under Qwen2.5-Omni.}\label{tab:apx6}\\
\toprule
\textbf{Field} & \textbf{Match} & \textbf{Contrast} & \textbf{Target} & \textbf{Complete} & \textbf{Dual-pair} \\
\midrule
\endfirsthead
\toprule
\textbf{Field} & \textbf{Match} & \textbf{Contrast} & \textbf{Target} & \textbf{Complete} & \textbf{Dual-pair} \\
\midrule
\endhead
\bottomrule
\endfoot
object & .432 & — & .419 & .550 & .464 \\
action & .337 & — & .210 & .563 & .344 \\
material & .574 & .064 & .111 & .215 & .380 \\
count & .673 & .007 & .158 & .077 & .608 \\
human specifics & .423 & .647 & .222 & .410 & .720 \\
pitch & .558 & .208 & .216 & .154 & .326 \\
loudness & .710 & .169 & .252 & .092 & .440 \\
timbre & .607 & .091 & .103 & .118 & .482 \\
duration & .673 & .079 & .079 & .103 & .552 \\
repetition & .732 & .297 & .473 & .182 & .596 \\
distance & .647 & .074 & .078 & .000 & .479 \\
direction & .421 & .000 & .148 & .103 & .222 \\
loudness dynamics & .557 & .213 & .380 & .278 & .591 \\
pitch dynamics & .583 & .400 & .362 & .250 & .256 \\
timbre dynamics & .630 & .333 & .280 & .579 & .357 \\
distance dynamics & .585 & .244 & .586 & .164 & .473 \\
direction dynamics & .574 & .189 & .461 & .091 & .405 \\
repetition dynamics & .593 & .340 & .370 & .319 & .375 \\
acoustic environment & .531 & .114 & .276 & .219 & .617 \\
location & .545 & .153 & .563 & .296 & .565 \\
emotion & .464 & .250 & .314 & .267 & .293 \\
style & .519 & .240 & .234 & .293 & .500 \\
temporal sequence & .219 & .024 & .269 & .379 & .031 \\
temporal concurrency & .108 & .094 & .067 & .376 & .031 \\
foreground-background & .006 & .000 & .187 & .376 & — \\
\end{longtable}
}

{
\footnotesize
\begin{longtable}{@{}l r r r r r@{}}
\caption{Leakage-scaled gain under Qwen3-Omni, with per-cell sample sizes in parentheses.}\label{tab:apx7}\\
\toprule
\textbf{Field} & \textbf{Match} & \textbf{Contrast} & \textbf{Target} & \textbf{Complete} & \textbf{Dual-pair} \\
\midrule
\endfirsthead
\toprule
\textbf{Field} & \textbf{Match} & \textbf{Contrast} & \textbf{Target} & \textbf{Complete} & \textbf{Dual-pair} \\
\midrule
\endhead
\bottomrule
\endfoot
object & .509 (876) & — & .420 (876) & .546 (876) & .583 (386) \\
action & .406 (630) & — & .165 (630) & .410 (629) & .498 (289) \\
material & .704 (108) & .125 (2107) & .253 (1037) & .580 (260) & .589 (185) \\
count & .818 (110) & .620 (3455) & .556 (2143) & .786 (418) & .780 (346) \\
human specifics & .788 (104) & .476 (12109) & .789 (5526) & .893 (859) & .842 (792) \\
pitch & .660 (104) & .309 (777) & .540 (428) & .292 (130) & .621 (95) \\
loudness & .852 (120) & .293 (5966) & .432 (1728) & .629 (499) & .655 (522) \\
timbre & .814 (112) & .141 (1433) & .205 (800) & .309 (136) & .669 (142) \\
duration & .764 (110) & .591 (984) & .610 (761) & .641 (156) & .771 (166) \\
repetition & .857 (112) & .568 (2354) & .355 (874) & .819 (341) & .777 (256) \\
distance & .863 (102) & .002 (4196) & .066 (1026) & .478 (366) & .499 (353) \\
direction & .458 (114) & .000 (68) & .492 (116) & .179 (78) & .306 (36) \\
loudness dynamics & .623 (154) & .739 (835) & .453 (395) & .649 (108) & .568 (88) \\
pitch dynamics & .688 (96) & .400 (20) & .866 (95) & .000 (50) & .385 (39) \\
timbre dynamics & .889 (54) & .667 (4) & .727 (26) & .158 (38) & .571 (14) \\
distance dynamics & .615 (130) & .526 (689) & .907 (1002) & .446 (110) & .484 (93) \\
direction dynamics & .556 (108) & .252 (127) & .921 (128) & .000 (53) & .541 (37) \\
repetition dynamics & .538 (104) & .555 (353) & .433 (428) & .418 (91) & .538 (65) \\
acoustic environment & .813 (128) & .863 (246) & .391 (624) & .356 (73) & .667 (60) \\
location & .782 (110) & .093 (236) & .534 (1248) & .526 (106) & .565 (69) \\
emotion & .911 (112) & .788 (208) & .862 (133) & .533 (98) & .512 (41) \\
style & .732 (108) & .400 (50) & .652 (77) & .452 (82) & .500 (30) \\
temporal sequence & .159 (4702) & .545 (2351) & .645 (4702) & .542 (4702) & .585 (159) \\
temporal concurrency & .019 (6248) & .716 (3120) & .546 (6248) & .697 (6244) & .374 (324) \\
foreground-background & .108 (1740) & .637 (870) & .520 (1740) & .583 (1740) & — \\
\end{longtable}
}

{
\footnotesize
\begin{longtable}{@{}l r r r r r@{}}
\caption{Leakage-scaled gain under AudioFlamingo-Next.}\label{tab:apx8}\\
\toprule
\textbf{Field} & \textbf{Match} & \textbf{Contrast} & \textbf{Target} & \textbf{Complete} & \textbf{Dual-pair} \\
\midrule
\endfirsthead
\toprule
\textbf{Field} & \textbf{Match} & \textbf{Contrast} & \textbf{Target} & \textbf{Complete} & \textbf{Dual-pair} \\
\midrule
\endhead
\bottomrule
\endfoot
object & .592 & — & .502 & .308 & .397 \\
action & .394 & — & .179 & .422 & .244 \\
material & .833 & .187 & .312 & .108 & .380 \\
count & .818 & .300 & .781 & .077 & .581 \\
human specifics & .885 & .730 & .802 & .070 & .659 \\
pitch & .604 & .201 & .197 & .015 & .347 \\
loudness & .867 & .561 & .152 & .024 & .411 \\
timbre & .821 & .000 & .393 & .000 & .338 \\
duration & .831 & .303 & .389 & .000 & .503 \\
repetition & .732 & .456 & .391 & .111 & .644 \\
distance & .824 & .000 & .107 & .000 & .318 \\
direction & .500 & .000 & .213 & .000 & .194 \\
loudness dynamics & .738 & .424 & .540 & .148 & .534 \\
pitch dynamics & .646 & .200 & .594 & .353 & .256 \\
timbre dynamics & .852 & .000 & .400 & .105 & .286 \\
distance dynamics & .738 & .548 & .745 & .000 & .430 \\
direction dynamics & .574 & .488 & .908 & .189 & .167 \\
repetition dynamics & .603 & .555 & .504 & .088 & .385 \\
acoustic environment & .781 & .187 & .554 & .000 & .400 \\
location & .764 & .102 & .510 & .075 & .449 \\
emotion & .768 & .779 & .794 & .329 & .195 \\
style & .741 & .600 & .638 & .238 & .500 \\
temporal sequence & .305 & .507 & .444 & .088 & .312 \\
temporal concurrency & .040 & .543 & .567 & .027 & .130 \\
foreground-background & .043 & .195 & .124 & .048 & — \\
\end{longtable}
}

\section{Probe Formats}\label{app:probes}

This appendix gives the question format posed to the judge for each probe family and works one instance through all five probes. For each marked field, which we call an instance, the annotation keeps two pieces of text. The canonical value is one label for all wordings of the same value: ``far away,'' ``in the distance,'' and ``distant'' all become ``far'', so one test applies to every caption with that value. The evidence span is the original wording, such as ``in the distance,'' so that an edit to the caption changes only those words. An instance is kept only if its value is explicit in the text and makes an audible difference. A caption may say that a car passes on Main Street, but the street name cannot be heard, so it yields no instance. Table~\ref{tab:probeexamples} poses all five probes for the instance whose supported caption is ``A dog barks in the distance'', with target field distance, evidence span ``in the distance'', canonical value far, and contrast alternative nearby.

{
\footnotesize
\begin{longtable}{@{}p{0.15\textwidth} p{0.65\textwidth} >{\raggedright\arraybackslash}p{0.12\textwidth}@{}}
\caption{The five probes, as posed for one distance instance.}\label{tab:probeexamples}\\
\toprule
\textbf{Probe} & \textbf{Probe question} & \textbf{Correct answer} \\
\midrule
\endfirsthead
\toprule
\textbf{Probe} & \textbf{Probe question} & \textbf{Correct answer} \\
\midrule
\endhead
\multicolumn{3}{@{}l@{}}{Supported caption: \textit{A dog barks in the distance}. Target field: distance.} \\
\midrule
\textit{Match} & ``Does the following caption accurately describe the audio? \textit{A dog barks in the distance}'' & Yes \\
 & ``Does the following caption accurately describe the audio? \textit{A train passes nearby}'' (a caption from another clip) & No \\
\addlinespace
\textit{Contrast} & ``Which caption more accurately describes the audio?\newline A. \textit{A dog barks in the distance} B. \textit{A dog barks nearby}'' & A \\
\addlinespace
\textit{Target} & ``Does \textit{a dog barking in the distance} accurately describe the distance aspect of this audio?'' & Yes \\
 & ``Does \textit{a dog barking nearby} accurately describe the distance aspect of this audio?'' & No \\
\addlinespace
\textit{Complete} (remove) & ``Which caption more accurately and completely describes the audio?\newline A. \textit{A dog barks} B. \textit{A dog barks in the distance}'' & B \\
\textit{Complete} (add) & ``Which caption more accurately and completely describes the audio?\newline A. \textit{A dog barks in the distance} B. \textit{A dog barks in the distance while a car horn sounds}'' & A \\
\addlinespace
\textit{Dual-pair} (clip 1) & ``Which caption most accurately and completely describes the audio?\newline A. \textit{A dog barks in the distance} B. \textit{A train passes nearby}\newline C. \textit{A dog barks in the distance while a car horn sounds} D. \textit{A dog barks}'' & A \\
\textit{Dual-pair} (clip 2) & (the same four options in the same order, with only the audio changed) & B \\
\bottomrule
\end{longtable}
}

\textit{Match}. Poses the complete caption for yes/no verification.

\begin{verbatim}Listen to the audio. Does the following caption accurately describe it?

"{caption}"

Please answer yes or no.
\end{verbatim}

\textit{Target}. Poses a yes/no question about one field value.

\begin{verbatim}Listen to the audio. Does "{value phrase}" accurately describe the
  {field} aspect of this audio?

Please answer yes or no.
\end{verbatim}

\textit{Contrast}. Asks which caption more accurately describes the audio.

\begin{verbatim}Listen to the audio. Which caption more accurately describes the audio?

A: {option 1}
B: {option 2}

Please answer with the letter only (A or B).
\end{verbatim}

\textit{Complete}. Asks which caption more accurately and completely describes the audio, in the same two-option format.

\begin{verbatim}Listen to the audio. Which caption more accurately and completely
  describes the audio?

A: {option 1}
B: {option 2}

Please answer with the letter only (A or B).
\end{verbatim}

\textit{Dual-pair}. Uses the four-option format below, posed once for each clip of the pair.

\begin{verbatim}Listen to the audio. Which caption most accurately and completely
  describes the audio?

A: {option}
B: {option}
C: {option}
D: {option}

Please answer with the letter only.
\end{verbatim}

The distractor options pair the supported caption with a version that removes the target field, a version that adds an unsupported detail, and captions from another source clip. In the dual-audio variant, the same text options are posed with two clips; the correct option changes with the audio while the text remains fixed.

For the validation probes, the edited captions are produced in two ways. For the twenty fields with opposing values, two edits are made by rule on the evidence span: \textit{Contrast} replaces the value with its opposite, and the remove variant of \textit{Complete} deletes the span. Two edits are written by the language model that annotates the captions, Qwen2.5-72B-Instruct: the phrase that \textit{Target} asks about, and the detail that the add variant of \textit{Complete} inserts. The same model then checks every edited caption against fixed criteria and discards the ones that fail, and we check a sample of the remaining probes by hand. For object, action, and the three inter-source relations, no language model is involved: the phrases follow templates, and the added details are taken from a fixed list of eight.

\subsection*{Benchmark Adaptation}

For scoring generated audio, \textit{Match} and \textit{Target} keep only their positive questions. \textit{Complete} keeps its equal mix of add and remove variants, with added details drawn from the anchor distribution. \textit{Contrast} offers the pair's two captions as options, and the \textit{Dual-pair} adds two distractors, a pair caption with an added event and the caption with the target field removed.

\section{Benchmark Value and Anchor Tables}\label{app:values}

This appendix lists the reviewed tables from which the benchmark prompts of Section~\ref{sec:benchmark} are rendered, the value pairs for the twenty fields with opposing values, the object and action groups, the scenario pairs for the three inter-source relation fields, and the anchor pool. Every row was reviewed by hand as described in Section~\ref{sec:promptconstructions}. For human specifics, the sounding person is itself the tested value, and its anchors are written $\langle$person$\rangle$.

{
\footnotesize
\begin{longtable}{@{}l l l@{}}
\caption{Value pairs for the twenty fields with opposing values.}\label{tab:apx9}\\
\toprule
\textbf{Field} & \textbf{Value A} & \textbf{Value B} \\
\midrule
\endfirsthead
\toprule
\textbf{Field} & \textbf{Value A} & \textbf{Value B} \\
\midrule
\endhead
\bottomrule
\endfoot
material & metal & wood \\
material & ceramic & stone \\
material & glass & plastic \\
count & a few & lots of \\
count & three & a group of \\
count & two & many \\
count & a single & several \\
count & a pair of & a dozen \\
human specifics & adult & baby \\
human specifics & boy & girl \\
human specifics & elderly & young \\
human specifics & female & male \\
human specifics & man & woman \\
human specifics & adult & child \\
human specifics & lady & man \\
human specifics & adult & infant \\
human specifics & adult & kid \\
pitch & deep & piercing \\
pitch & high frequency & low frequency \\
pitch & high-pitched & low-pitched \\
loudness & deafening & faint \\
loudness & loudly & quietly \\
loudness & noisily & softly \\
loudness & blaring & soft \\
loudness & booming & gentle \\
loudness & loud & quiet \\
timbre & clear & muffled \\
timbre & crisp & dull \\
timbre & mellow & harsh \\
timbre & smooth & raspy \\
timbre & buzzing & squeaky \\
duration & brief & prolonged \\
duration & briefly & for a long time \\
duration & long & short \\
duration & long-lasting & short-lived \\
duration & momentary & sustained \\
repetition & continuously & over and over \\
repetition & once & three times \\
repetition & twice & several times \\
repetition & once & repeatedly \\
repetition & constantly & intermittently \\
distance & close & distant \\
distance & close by & far away \\
distance & far off & up close \\
distance & in the distance & nearby \\
distance & a long distance away & a short distance away \\
direction & above & below \\
direction & behind & in front \\
direction & from above & from below \\
direction & from the left & from the right \\
loudness dynamics & fading in & fading out \\
loudness dynamics & gets louder & gets quieter \\
loudness dynamics & building up & dies down \\
pitch dynamics & ascending & descending \\
pitch dynamics & decreasing in pitch & increasing in pitch \\
pitch dynamics & falling in pitch & rising in pitch \\
pitch dynamics & gets higher & gets lower \\
pitch dynamics & getting higher & getting lower \\
timbre dynamics & becoming distorted & becoming crisper \\
timbre dynamics & becoming harsher & becoming smoother \\
timbre dynamics & brightening & darkening \\
timbre dynamics & becoming clearer & becoming muffled \\
distance dynamics & fading into the distance & drawing near \\
distance dynamics & getting closer & moving away \\
distance dynamics & approaching & going away \\
direction dynamics & moving around & moving back and forth \\
direction dynamics & passing by & staying in place \\
repetition dynamics & faster and faster & slower and slower \\
repetition dynamics & at irregular intervals & at regular intervals \\
repetition dynamics & getting faster & getting slower \\
repetition dynamics & without pause & starting and stopping \\
repetition dynamics & slowing down & speeding up \\
acoustic environment & in a parking garage & in a carpeted room \\
acoustic environment & in a tunnel & in an open field \\
acoustic environment & indoor & outdoor \\
acoustic environment & large hall & small room \\
acoustic environment & with a faint echo & with a strong echo \\
acoustic environment & enclosed & open space \\
location & by a city street & by a highway \\
location & kitchen & farm \\
location & park & street \\
location & at a train station & in a restaurant \\
location & beach & forest \\
location & in an office & at a playground \\
location & in a church & at a construction site \\
emotion & angry & calm \\
emotion & anxious & cheerful \\
emotion & excited & fearful \\
emotion & happy & sad \\
emotion & joyful & mournful \\
emotion & playful & solemn \\
emotion & fearful & joyful \\
emotion & calm & frantic \\
style & horror & cartoon \\
style & sci-fi & realistic \\
style & cinematic & 8-bit retro \\
\end{longtable}
}

{
\footnotesize
\begin{longtable}{@{}l l p{0.60\textwidth}@{}}
\caption{Object and action groups. An object group lists sound sources that share the action that names it, and an action group lists actions attested for the source that names it.}\label{tab:apx10}\\
\toprule
\textbf{Kind} & \textbf{Group} & \textbf{Members} \\
\midrule
\endfirsthead
\toprule
\textbf{Kind} & \textbf{Group} & \textbf{Members} \\
\midrule
\endhead
\bottomrule
\endfoot
object group & bang & firework, hammer \\
object group & beat & drum, heart \\
object group & beep & car, microwave, phone, truck \\
object group & boom & bass drum, thunder \\
object group & buzz & bee, doorbell, engine, fly, machine, motor \\
object group & chime & clock, doorbell \\
object group & chirp & bird, cricket, frog, insect, smoke detector, sparrow \\
object group & clatter & dish, typewriter \\
object group & click & heels, keyboard \\
object group & coo & baby, pigeon \\
object group & crack & ice, whip \\
object group & crash & cymbal, wave \\
object group & flap & bird, flag \\
object group & fly & aircraft, bee, helicopter, insect \\
object group & grunt & man, pig \\
object group & gurgle & baby, drain \\
object group & hiss & cat, snake, steam, tire \\
object group & honk & car, goose \\
object group & howl & wind, wolf \\
object group & hum & person, refrigerator, traffic, train \\
object group & play & cello, guitar, piano, violin \\
object group & ring & church bell, telephone \\
object group & roar & crowd, engine, jet, lion \\
object group & rumble & stomach, thunder, train, truck \\
object group & run & engine, horse, train, water \\
object group & scream & seagull, woman \\
object group & screech & owl, tire \\
object group & sing & whale, woman \\
object group & snore & dog, person \\
object group & sputter & engine, faucet \\
object group & squeak & door, mouse \\
object group & squeal & car brakes, pig \\
object group & wail & baby, siren \\
object group & whine & dog, drill, mosquito, vacuum cleaner \\
object group & whir & fan, helicopter \\
object group & whistle & bird, kettle, train, wind \\
action group & baby & babble, coo, cry, giggle, laugh, whimper \\
action group & bell & clang, clink, jingle, toll \\
action group & bird & chirp, flap, sing, squawk \\
action group & car & honk, skid \\
action group & cat & growl, hiss, meow, purr, scratch, yowl \\
action group & crowd & boo, cheer, clap, groan, laugh, whistle \\
action group & dog & bark, growl, pant, whimper \\
action group & door & bang, creak, slam, swing \\
action group & drum & beat, roll \\
action group & engine & idle, rev \\
action group & fire & crackle, roar \\
action group & glass & clink, shatter \\
action group & goat & bleat, scream \\
action group & goose & hiss, honk \\
action group & hen & cluck, squawk \\
action group & horse & gallop, neigh, snort, trot \\
action group & insect & buzz, chirp \\
action group & man & cough, laugh, shout, sneeze \\
action group & owl & hoot, screech \\
action group & person & clap, groan, hum, laugh, snore, whistle \\
action group & phone & buzz, chime \\
action group & pig & oink, squeal \\
action group & rain & patter, pour \\
action group & river & roar, trickle \\
action group & rooster & cluck, crow \\
action group & shower & drip, run \\
action group & siren & blip, wail \\
action group & thunder & boom, crack \\
action group & train & brake, chug, pass, screech \\
action group & water & drip, run, splash, trickle \\
action group & wave & crash, lap \\
action group & wind & blow, rustle \\
action group & woman & hum, laugh, sing, sneeze \\
\end{longtable}
}

{
\footnotesize
\begin{longtable}{@{}l l l@{}}
\caption{Scenario pairs for the three inter-source relation fields. Each event is written as object / action; arrangements are written with \emph{then} (sequence), \emph{while} (concurrency), and \emph{over} (foreground over background).}\label{tab:apx11}\\
\toprule
\textbf{Field} & \textbf{Arrangement A} & \textbf{Arrangement B} \\
\midrule
\endfirsthead
\toprule
\textbf{Field} & \textbf{Arrangement A} & \textbf{Arrangement B} \\
\midrule
\endhead
\bottomrule
\endfoot
temporal sequence & engine / idle then engine / rev & engine / rev then engine / idle \\
temporal sequence & dog / bark then man / laugh & man / laugh then dog / bark \\
temporal sequence & duck / quack then man / laugh & man / laugh then duck / quack \\
temporal sequence & bird / chirp then man / whistle & man / whistle then bird / chirp \\
temporal sequence & man / cough then toilet / flush & toilet / flush then man / cough \\
temporal sequence & engine / start then man / sing & man / sing then engine / start \\
temporal sequence & goat / bleat then man / laugh & man / laugh then goat / bleat \\
temporal sequence & engine / rev then man / cough & man / cough then engine / rev \\
temporal sequence & dog / bark then woman / laugh & woman / laugh then dog / bark \\
temporal sequence & crowd / cheer then man / laugh & man / laugh then crowd / cheer \\
temporal sequence & engine / run then man / whistle & man / whistle then engine / run \\
temporal sequence & water / run then woman / sing & woman / sing then water / run \\
temporal sequence & motorcycle / idle then motorcycle / rev & motorcycle / rev then motorcycle / idle \\
temporal sequence & cat / meow then man / sneeze & man / sneeze then cat / meow \\
temporal sequence & man / laugh then plastic / crinkle & plastic / crinkle then man / laugh \\
temporal sequence & woman / sneeze then woman / laugh & woman / laugh then woman / sneeze \\
temporal sequence & bee / buzz then man / whistle & man / whistle then bee / buzz \\
temporal sequence & baby / cry then man / cough & man / cough then baby / cry \\
temporal sequence & crowd / applaud then man / whistle & man / whistle then crowd / applaud \\
temporal sequence & keyboard / click then man / whistle & man / whistle then keyboard / click \\
temporal sequence & engine / run then horn / honk & horn / honk then engine / run \\
temporal sequence & train / approach then horn / blow & horn / blow then train / approach \\
temporal sequence & man / whistle then horn / honk & horn / honk then man / whistle \\
temporal sequence & man / cough then man / whistle & man / whistle then man / cough \\
temporal sequence & telephone / ring then man / laugh & man / laugh then telephone / ring \\
temporal sequence & match / strike then fire / crackle & fire / crackle then match / strike \\
temporal sequence & cork / pop then liquid / pour & liquid / pour then cork / pop \\
temporal sequence & gun / fire then bird / flap & bird / flap then gun / fire \\
temporal sequence & doorbell / ring then dog / bark & dog / bark then doorbell / ring \\
temporal sequence & door / bang then man / whistle & man / whistle then door / bang \\
temporal sequence & baby / cry then woman / sing & woman / sing then baby / cry \\
temporal sequence & glass / shatter then dog / bark & dog / bark then glass / shatter \\
temporal sequence & door / slam then baby / cry & baby / cry then door / slam \\
temporal sequence & horn / honk then engine / rev & engine / rev then horn / honk \\
temporal sequence & duck / quack then water / splash & water / splash then duck / quack \\
temporal sequence & cat / meow then dog / bark & dog / bark then cat / meow \\
temporal sequence & sheep / bleat then dog / bark & dog / bark then sheep / bleat \\
temporal sequence & bell / ring then crowd / cheer & crowd / cheer then bell / ring \\
temporal sequence & person / whistle then dog / bark & dog / bark then person / whistle \\
temporal sequence & microwave / beep then man / laugh & man / laugh then microwave / beep \\
temporal sequence & kettle / whistle then man / sing & man / sing then kettle / whistle \\
temporal sequence & hammer / pound then drill / run & drill / run then hammer / pound \\
temporal sequence & saw / cut then hammer / pound & hammer / pound then saw / cut \\
temporal sequence & clock / chime then person / walk & person / walk then clock / chime \\
temporal sequence & train / honk then dog / bark & dog / bark then train / honk \\
temporal sequence & alarm / sound then person / walk & person / walk then alarm / sound \\
temporal sequence & car / honk then man / shout & man / shout then car / honk \\
temporal sequence & toilet / flush then door / close & door / close then toilet / flush \\
temporal sequence & frog / croak then owl / hoot & owl / hoot then frog / croak \\
temporal sequence & rooster / crow then dog / bark & dog / bark then rooster / crow \\
temporal concurrency & bird / chirp while man / whistle & bird / chirp then man / whistle \\
temporal concurrency & dog / bark while man / cough & dog / bark then man / cough \\
temporal concurrency & keyboard / click while man / cough & keyboard / click then man / cough \\
temporal concurrency & baby / cry while woman / sing & baby / cry then woman / sing \\
temporal concurrency & engine / run while man / whistle & engine / run then man / whistle \\
temporal concurrency & man / cough while plastic / crinkle & man / cough then plastic / crinkle \\
temporal concurrency & man / sing while water / run & man / sing then water / run \\
temporal concurrency & cat / meow while woman / laugh & cat / meow then woman / laugh \\
temporal concurrency & engine / rev while tire / squeal & engine / rev then tire / squeal \\
temporal concurrency & duck / quack while man / laugh & duck / quack then man / laugh \\
temporal concurrency & man / whistle while piano / play & man / whistle then piano / play \\
temporal concurrency & frog / croak while cricket / chirp & frog / croak then cricket / chirp \\
temporal concurrency & wiper / squeak while rain / fall & wiper / squeak then rain / fall \\
temporal concurrency & seagull / cry while wave / crash & seagull / cry then wave / crash \\
temporal concurrency & sheep / bleat while dog / bark & sheep / bleat then dog / bark \\
temporal concurrency & dog / bark while piano / play & dog / bark then piano / play \\
temporal concurrency & baby / cry while violin / play & baby / cry then violin / play \\
temporal concurrency & man / whistle while rain / fall & man / whistle then rain / fall \\
temporal concurrency & dog / bark while vacuum / run & dog / bark then vacuum / run \\
temporal concurrency & bird / chirp while water / run & bird / chirp then water / run \\
temporal concurrency & telephone / ring while guitar / play & telephone / ring then guitar / play \\
temporal concurrency & engine / idle while piano / play & engine / idle then piano / play \\
temporal concurrency & kettle / whistle while violin / play & kettle / whistle then violin / play \\
temporal concurrency & man / whistle while keyboard / click & man / whistle then keyboard / click \\
temporal concurrency & dog / bark while rain / fall & dog / bark then rain / fall \\
temporal concurrency & siren / wail while crowd / cheer & siren / wail then crowd / cheer \\
temporal concurrency & drill / run while hammer / pound & drill / run then hammer / pound \\
temporal concurrency & cat / meow while bird / chirp & cat / meow then bird / chirp \\
temporal concurrency & horse / trot while bird / chirp & horse / trot then bird / chirp \\
temporal concurrency & guitar / play while crowd / cheer & guitar / play then crowd / cheer \\
temporal concurrency & bee / buzz while bird / chirp & bee / buzz then bird / chirp \\
temporal concurrency & train / pass while bell / ring & train / pass then bell / ring \\
temporal concurrency & baby / cry while dog / bark & baby / cry then dog / bark \\
temporal concurrency & man / whistle while wind / blow & man / whistle then wind / blow \\
temporal concurrency & woman / sing while engine / run & woman / sing then engine / run \\
temporal concurrency & person / clap while piano / play & person / clap then piano / play \\
temporal concurrency & dog / bark while thunder / rumble & dog / bark then thunder / rumble \\
temporal concurrency & bird / chirp while lawnmower / run & bird / chirp then lawnmower / run \\
temporal concurrency & man / whistle while printer / run & man / whistle then printer / run \\
temporal concurrency & crowd / cheer while piano / play & crowd / cheer then piano / play \\
temporal concurrency & duck / quack while water / run & duck / quack then water / run \\
temporal concurrency & phone / buzz while keyboard / click & phone / buzz then keyboard / click \\
temporal concurrency & siren / wail while dog / bark & siren / wail then dog / bark \\
temporal concurrency & engine / run while person / whistle & engine / run then person / whistle \\
temporal concurrency & rain / fall while thunder / rumble & rain / fall then thunder / rumble \\
temporal concurrency & bell / ring while crowd / cheer & bell / ring then crowd / cheer \\
temporal concurrency & vacuum / run while violin / play & vacuum / run then violin / play \\
temporal concurrency & airplane / fly while man / whistle & airplane / fly then man / whistle \\
temporal concurrency & motorcycle / rev while crowd / cheer & motorcycle / rev then crowd / cheer \\
temporal concurrency & baby / cry while water / run & baby / cry then water / run \\
foreground-background & bird / chirp over man / whistle & man / whistle over bird / chirp \\
foreground-background & engine / run over man / whistle & man / whistle over engine / run \\
foreground-background & dog / bark over man / whistle & man / whistle over dog / bark \\
foreground-background & man / sing over water / run & water / run over man / sing \\
foreground-background & insect / buzz over man / cough & man / cough over insect / buzz \\
foreground-background & baby / cry over person / snore & person / snore over baby / cry \\
foreground-background & bird / chirp over insect / buzz & insect / buzz over bird / chirp \\
foreground-background & man / whistle over pigeon / coo & pigeon / coo over man / whistle \\
foreground-background & bird / chirp over dog / bark & dog / bark over bird / chirp \\
foreground-background & bell / chime over person / clap & person / clap over bell / chime \\
foreground-background & cow / moo over tractor / run & tractor / run over cow / moo \\
foreground-background & typewriter / clack over clock / tick & clock / tick over typewriter / clack \\
foreground-background & goat / bleat over stream / flow & stream / flow over goat / bleat \\
foreground-background & owl / hoot over fire / crackle & fire / crackle over owl / hoot \\
foreground-background & man / whistle over guitar / play & guitar / play over man / whistle \\
foreground-background & dog / bark over car / honk & car / honk over dog / bark \\
foreground-background & baby / cry over piano / play & piano / play over baby / cry \\
foreground-background & bird / chirp over water / run & water / run over bird / chirp \\
foreground-background & crowd / cheer over violin / play & violin / play over crowd / cheer \\
foreground-background & telephone / ring over man / cough & man / cough over telephone / ring \\
foreground-background & dog / bark over baby / cry & baby / cry over dog / bark \\
foreground-background & siren / wail over man / laugh & man / laugh over siren / wail \\
foreground-background & rain / fall over man / sing & man / sing over rain / fall \\
foreground-background & piano / play over woman / sing & woman / sing over piano / play \\
foreground-background & crowd / cheer over guitar / play & guitar / play over crowd / cheer \\
foreground-background & duck / quack over water / splash & water / splash over duck / quack \\
foreground-background & engine / run over piano / play & piano / play over engine / run \\
foreground-background & hammer / pound over man / whistle & man / whistle over hammer / pound \\
foreground-background & bell / ring over crowd / cheer & crowd / cheer over bell / ring \\
foreground-background & vacuum / run over violin / play & violin / play over vacuum / run \\
foreground-background & cat / meow over man / whistle & man / whistle over cat / meow \\
foreground-background & train / pass over man / whistle & man / whistle over train / pass \\
foreground-background & thunder / rumble over rain / fall & rain / fall over thunder / rumble \\
foreground-background & keyboard / click over guitar / play & guitar / play over keyboard / click \\
foreground-background & horse / trot over bird / chirp & bird / chirp over horse / trot \\
foreground-background & motorcycle / rev over crowd / cheer & crowd / cheer over motorcycle / rev \\
foreground-background & guitar / play over man / sing & man / sing over guitar / play \\
foreground-background & water / splash over crowd / cheer & crowd / cheer over water / splash \\
foreground-background & drum / beat over crowd / cheer & crowd / cheer over drum / beat \\
foreground-background & dog / bark over lawnmower / run & lawnmower / run over dog / bark \\
foreground-background & owl / hoot over frog / croak & frog / croak over owl / hoot \\
foreground-background & person / whistle over dog / bark & dog / bark over person / whistle \\
foreground-background & alarm / sound over man / snore & man / snore over alarm / sound \\
foreground-background & kettle / whistle over man / whistle & man / whistle over kettle / whistle \\
foreground-background & saw / cut over hammer / pound & hammer / pound over saw / cut \\
foreground-background & bee / buzz over bird / chirp & bird / chirp over bee / buzz \\
foreground-background & sheep / bleat over dog / bark & dog / bark over sheep / bleat \\
foreground-background & airplane / fly over man / whistle & man / whistle over airplane / fly \\
foreground-background & clock / tick over man / whistle & man / whistle over clock / tick \\
foreground-background & horn / honk over crowd / cheer & crowd / cheer over horn / honk \\
\end{longtable}
}

{
\footnotesize
\begin{longtable}{@{}l l p{0.55\textwidth}@{}}
\caption{Anchor pool. Each anchor is an object--action event, listed with the fields whose value pairs it carries.}\label{tab:apx12}\\
\toprule
\textbf{Object} & \textbf{Action} & \textbf{Fields} \\
\midrule
\endfirsthead
\toprule
\textbf{Object} & \textbf{Action} & \textbf{Fields} \\
\midrule
\endhead
\bottomrule
\endfoot
accordion & play & timbre \\
airplane & fly & distance, direction, loudness dynamics, timbre dynamics, distance dynamics \\
alarm & sound & pitch, duration, pitch dynamics, location, style \\
ambulance & wail & distance dynamics, direction dynamics \\
baby & cry & loudness, duration, distance, acoustic environment, location, style \\
basketball & bounce & style \\
bee & buzz & direction, distance dynamics, direction dynamics \\
bell & chime & pitch \\
bell & ring & count, pitch, loudness, timbre, duration, repetition, distance, distance dynamics, acoustic environment, location \\
bench & creak & material \\
bicycle & ring & direction dynamics \\
bird & chirp & count, loudness, repetition, distance, direction, direction dynamics, repetition dynamics, location, style \\
bird & sing & pitch, pitch dynamics \\
bowl & scrape & material \\
box & thud & material \\
bucket & hit & material \\
buzzer & sound & pitch \\
car & honk & direction dynamics, style \\
cat & meow & count, repetition, distance, distance dynamics, direction dynamics, location \\
cello & play & emotion \\
chair & scrape & material \\
clock & tick & repetition dynamics, style \\
cow & moo & count, loudness, direction dynamics \\
crow & caw & count, direction \\
crowd & applaud & duration \\
crowd & cheer & loudness, duration, distance, loudness dynamics, timbre dynamics, distance dynamics, acoustic environment, style \\
cup & clink & material \\
dish & clank & material \\
dog & bark & count, loudness, duration, repetition, distance, loudness dynamics, distance dynamics, direction dynamics, repetition dynamics, acoustic environment, location \\
dog & growl & direction dynamics \\
dog & whine & pitch dynamics \\
door & bang & material \\
door & slam & material, repetition \\
doorbell & ring & repetition, acoustic environment, style \\
drawer & slide & material \\
drum & beat & pitch, repetition, loudness dynamics, repetition dynamics, style \\
duck & quack & count, repetition, direction dynamics \\
engine & idle & timbre, timbre dynamics \\
engine & rev & pitch \\
engine & run & pitch, loudness, timbre, duration, distance, loudness dynamics, pitch dynamics, timbre dynamics, distance dynamics, direction dynamics, location \\
fan & hum & timbre, loudness dynamics, timbre dynamics \\
firework & bang & direction \\
floor & creak & material \\
flute & play & pitch \\
fly & buzz & direction dynamics \\
frog & croak & count \\
gate & slide & material \\
glass & shatter & style \\
goat & bleat & count \\
goose & honk & distance dynamics \\
guitar & play & timbre dynamics, emotion \\
harmonica & play & timbre \\
helicopter & fly & direction, loudness dynamics, distance dynamics, direction dynamics \\
helicopter & hover & direction, timbre dynamics \\
horn & blow & pitch \\
horn & honk & count, pitch, loudness, timbre, duration, repetition, distance, repetition dynamics, acoustic environment, style \\
horse & gallop & location \\
horse & neigh & direction dynamics \\
horse & trot & distance dynamics \\
insect & buzz & direction \\
jet & fly & direction, direction dynamics \\
kettle & whistle & pitch, loudness dynamics, pitch dynamics, timbre dynamics, style \\
keyboard & click & loudness, repetition dynamics \\
lawnmower & run & direction dynamics \\
machine & beep & repetition dynamics \\
man & scream & emotion \\
man & sing & pitch dynamics, emotion \\
man & walk & acoustic environment \\
motor & hum & pitch dynamics \\
motorcycle & idle & pitch dynamics \\
motorcycle & rev & count, timbre dynamics, distance dynamics, direction dynamics \\
owl & hoot & count, direction \\
$\langle$person$\rangle$ & cheer & human specifics \\
person & clap & repetition, repetition dynamics, acoustic environment \\
$\langle$person$\rangle$ & cough & human specifics \\
person & cough & location \\
$\langle$person$\rangle$ & cry & human specifics \\
$\langle$person$\rangle$ & grunt & human specifics \\
person & hum & direction dynamics, emotion \\
person & laugh & emotion \\
$\langle$person$\rangle$ & laugh & human specifics \\
person & run & distance dynamics \\
person & scream & emotion \\
$\langle$person$\rangle$ & scream & human specifics \\
$\langle$person$\rangle$ & shout & human specifics \\
person & shuffle & direction \\
$\langle$person$\rangle$ & sing & human specifics \\
$\langle$person$\rangle$ & sneeze & human specifics \\
person & sneeze & repetition \\
person & snore & distance \\
$\langle$person$\rangle$ & snore & human specifics \\
person & walk & distance dynamics \\
person & whistle & pitch, timbre, pitch dynamics, direction dynamics, location, emotion \\
piano & play & location, emotion \\
pipe & tap & material \\
plate & clank & material \\
rain & fall & loudness dynamics, timbre dynamics \\
seagull & cry & direction \\
sheep & bleat & count, direction dynamics \\
shutter & bang & material \\
siren & blare & pitch \\
siren & sound & pitch, pitch dynamics, distance dynamics, direction dynamics \\
siren & wail & pitch, duration, distance, loudness dynamics, timbre dynamics, location, style \\
spoon & clatter & material \\
surface & scratch & material \\
surface & tap & material \\
table & knock & material \\
telephone & ring & pitch, repetition, repetition dynamics, location, style \\
thunder & roar & repetition, direction \\
thunder & rumble & loudness, distance, direction, loudness dynamics, distance dynamics, style \\
traffic & hum & loudness dynamics \\
train & pass & loudness dynamics, timbre dynamics, style \\
train & rumble & distance dynamics, direction dynamics \\
train & whistle & distance dynamics, direction dynamics \\
tray & clatter & material \\
truck & honk & direction dynamics \\
truck & rumble & distance dynamics, direction dynamics \\
typewriter & clack & style \\
vacuum & run & timbre, timbre dynamics \\
vehicle & drive & loudness dynamics, distance dynamics \\
violin & play & timbre, loudness dynamics, acoustic environment, location, emotion \\
water & run & loudness dynamics \\
water & splash & loudness, duration \\
wind & blow & loudness, timbre, duration, loudness dynamics \\
woman & sing & emotion \\
woodpecker & peck & repetition, repetition dynamics \\
\end{longtable}
}

\section{CLAP, FAD, and KAD Measurement}\label{app:clap}

The CLAP score is computed with LAION-CLAP \citep{Wu2023LAIONCLAP} (checkpoint 630k-audioset-fusion-best), each model scored as the mean over its 2,500 benchmark outputs and over the 953 clips it generates from the AudioCaps test captions, one caption per available test recording. FAD and KAD are computed with the kadtk toolkit \citep{Chung2025KAD} on PANNs Wavegram-Logmel-CNN14 embeddings, against the 953 real recordings, which enter Table~\ref{tab:metrics} as the reference row with both distances zero by construction. Figure~\ref{fig:clapscatter} plots the CLAP score on the benchmark outputs against the benchmark aggregate of Table~\ref{tab:benchmark}; over the eleven models the Spearman correlation between the two is .26.

\begin{center}
\scriptsize
\setlength{\tabcolsep}{3pt}
\captionof{table}{Benchmark aggregate (normalized gain) and CLAP, FAD, and KAD readings for the eleven models. Best value per column in bold, lower is better for FAD and KAD.}\label{tab:metrics}
\begin{tabular}{@{}l r r r r r@{}}
\toprule
\textbf{Model} & \textbf{Benchmark} & \textbf{CLAP (benchmark outputs)} & \textbf{CLAP (AudioCaps captions)} & \textbf{FAD} & \textbf{KAD} \\
\midrule
EzAudio & \textbf{.401} & .324 & .517 & \textbf{13.8} & \textbf{0.13} \\
TangoFlux & .394 & .339 & \textbf{.544} & 19.9 & 0.59 \\
Tango 2 & .342 & .301 & .528 & 16.7 & 0.43 \\
AudioX & .335 & .354 & .475 & 16.2 & 0.47 \\
Stable Audio 3 SFX & .328 & .371 & .317 & 28.8 & 2.18 \\
Stable Audio 3 Medium & .343 & .390 & .329 & 24.9 & 1.64 \\
Stable Audio Open & .325 & \textbf{.422} & .295 & 37.4 & 4.29 \\
AudioGen & .300 & .311 & .467 & 14.0 & 0.21 \\
MMAudio & .301 & .346 & .482 & 15.6 & 0.38 \\
AudioLDM 2 & .278 & .318 & .407 & 21.0 & 1.53 \\
MAGNeT & .263 & .310 & .376 & 32.2 & 3.33 \\
\midrule
\textit{Real recordings (reference)} & — & — & .498 & 0 & 0 \\
\bottomrule
\end{tabular}
\end{center}

\begin{center}
\includegraphics[width=3.4in]{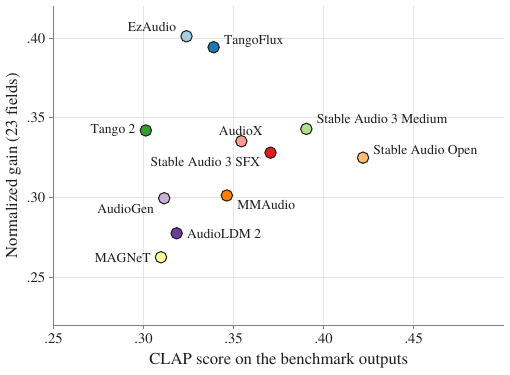}
\captionof{figure}{CLAP score on the benchmark outputs against the normalized gain of Table~\ref{tab:benchmark}, one point per model.}\label{fig:clapscatter}
\end{center}

\section{Aggregation Protocol and Stability}\label{app:aggregation}

Every benchmark number in \S\ref{sec:results} averages three complete generation runs and, for the choice probes, permuted option orders: both orders for the two-option probes and four Latin-square orders for the \textit{Dual-pair}, with the pair product taken within each order and the control averaged over the same orders. Table~\ref{tab:perrun} reports each model's normalized gain per run, after order averaging within the run. The three runs agree closely. The per-run totals stay within .027 of one another for every model, and averaging over option orders on its own moves model totals by at most .004 and changes one adjacent pair, MMAudio and AudioGen, whose totals differ by .002. EzAudio is ahead of TangoFlux in each run. Prompt-sampling uncertainty is estimated with a bootstrap over prompts, 2,000 replicates resampled within field at the prompt or pair level with the control floors resampled jointly; Table~\ref{tab:bootstrapci} reports the resulting intervals.

\begin{center}\begin{minipage}{\textwidth}\centering
\footnotesize
\captionof{table}{Normalized gain per generation run, after order averaging. Range = max - min across the three runs.}\label{tab:perrun}
\begin{tabular}{@{}l r r r r@{}}
\toprule
\textbf{Model} & \textbf{Run 1} & \textbf{Run 2} & \textbf{Run 3} & \textbf{Range} \\
\midrule
EzAudio & .397 & .398 & .409 & .011 \\
TangoFlux & .395 & .393 & .395 & .002 \\
Stable Audio 3 Medium & .347 & .341 & .341 & .006 \\
Tango 2 & .344 & .342 & .341 & .003 \\
AudioX & .343 & .338 & .325 & .018 \\
Stable Audio 3 SFX & .331 & .327 & .326 & .005 \\
Stable Audio Open & .328 & .314 & .332 & .018 \\
MMAudio & .303 & .294 & .307 & .013 \\
AudioGen & .289 & .298 & .312 & .023 \\
AudioLDM 2 & .281 & .272 & .280 & .008 \\
MAGNeT & .275 & .249 & .264 & .026 \\
\bottomrule
\end{tabular}
\end{minipage}\end{center}

\begin{center}\begin{minipage}{\textwidth}\centering
\footnotesize
\captionof{table}{Normalized gain and \textit{Match} with bootstrap 95\% confidence intervals.}\label{tab:bootstrapci}
\begin{tabular}{@{}l r c r c@{}}
\toprule
\textbf{Model} & \textbf{Normalized gain} & \textbf{95\% CI} & \textbf{Match} & \textbf{95\% CI} \\
\midrule

EzAudio & .401 & [.381, .422] & .840 & [.830, .849] \\
TangoFlux & .394 & [.373, .415] & .811 & [.801, .821] \\
Stable Audio 3 Medium & .343 & [.323, .363] & .713 & [.701, .726] \\
Tango 2 & .342 & [.321, .361] & .777 & [.765, .788] \\
AudioX & .335 & [.316, .356] & .773 & [.762, .784] \\
Stable Audio 3 SFX & .328 & [.308, .347] & .742 & [.730, .755] \\
Stable Audio Open & .325 & [.305, .344] & .729 & [.716, .742] \\
MMAudio & .301 & [.283, .320] & .702 & [.689, .714] \\
AudioGen & .300 & [.281, .318] & .738 & [.726, .749] \\
AudioLDM 2 & .278 & [.260, .295] & .680 & [.666, .693] \\
MAGNeT & .263 & [.244, .280] & .724 & [.712, .736] \\
\bottomrule
\end{tabular}
\end{minipage}\end{center}

\subsection*{Aggregates without the ceiling}\label{app:floor}

Table~\ref{tab:rawscores} lists the raw per-field scores of all 25 fields, the judge's mean probability of the target answer, from which the normalized gains of Table~\ref{tab:benchmark} are computed. Table~\ref{tab:floor} reports three aggregates that do not use the human ceiling: the normalized gain computed without the ceiling, \((S - F)/(1 - F)\), averaged over all 25 fields, with bootstrap 95\% confidence intervals from the same resamples as Table~\ref{tab:bootstrapci}; a reliability-weighted variant, in which each field is weighted by the judge's reliability on that field, measured in the validation study as the leakage-scaled gain of the field's selected probe (the Judge reliability column of Table~\ref{tab:benchmark}); and the raw mean of the 25 field scores. It is the normalized gain of \S\ref{sec:ceiling} with the maximum score, 1, in place of the measured ceiling, so it is lower for every model and rests on distance and location as well; as audio-language judges improve, the ceilings move toward 1 and the two aggregates converge. The ordering is the same as under the ceiling except that four pairs of adjacent models exchange places, including the two leaders.

\begin{center}\begin{minipage}{\textwidth}\centering
\footnotesize
\captionof{table}{Aggregates without the ceiling: normalized gain \((S - F)/(1 - F)\) over the 25 fields with bootstrap 95\% confidence intervals, its reliability-weighted variant, and the raw mean of the field scores.}\label{tab:floor}
\begin{tabular}{@{}l r c r r@{}}
\toprule
\textbf{Model} & \textbf{Without ceiling} & \textbf{95\% CI} & \textbf{Reliability-weighted} & \textbf{Raw mean} \\
\midrule
TangoFlux & .322 & [.307, .337] & .340 & .410 \\
EzAudio & .321 & [.307, .336] & .338 & .406 \\
Tango 2 & .288 & [.272, .302] & .308 & .378 \\
Stable Audio 3 Medium & .277 & [.263, .292] & .297 & .367 \\
Stable Audio 3 SFX & .270 & [.254, .285] & .290 & .361 \\
AudioX & .269 & [.254, .284] & .285 & .361 \\
Stable Audio Open & .263 & [.247, .278] & .277 & .355 \\
AudioGen & .249 & [.235, .263] & .266 & .346 \\
MMAudio & .246 & [.232, .259] & .257 & .340 \\
AudioLDM 2 & .229 & [.215, .242] & .244 & .323 \\
MAGNeT & .226 & [.211, .239] & .247 & .324 \\
\bottomrule
\end{tabular}
\end{minipage}\end{center}
\begin{table}[htbp]
\centering
\setlength{\tabcolsep}{2.5pt}
\scriptsize
\caption{Raw per-field scores of the eleven models, the judge's mean probability of the target answer, with the reference columns of Table~\ref{tab:benchmark}; three best models per row shaded. Distance and location are judge-limited on generated clips (\S\ref{sec:ceiling}) and have no ceiling. SA3, Stable Audio 3; SAO, Stable Audio Open.}
\label{tab:rawscores}
\begin{tabular}{@{}>{\raggedright\arraybackslash}p{0.135\textwidth} l r r r r | r r r r r r r r r r r @{}}
\toprule
\multicolumn{1}{@{}c}{\underline{\textbf{Field}}} & \multicolumn{1}{c}{\underline{\textbf{Probe}}} & \multicolumn{4}{c|}{\underline{\textbf{Reference}}} & \multicolumn{11}{c}{\underline{\textbf{Models}}} \\
 & & \rotatebox[origin=l]{90}{\textbf{Judge reliability}} & \rotatebox[origin=l]{90}{\textbf{Control}} & \rotatebox[origin=l]{90}{\textbf{Real audio}} & \rotatebox[origin=l]{90}{\textbf{Ceiling}} & \rotatebox[origin=l]{90}{\textbf{EzAudio}} & \rotatebox[origin=l]{90}{\textbf{TangoFlux}} & \rotatebox[origin=l]{90}{\textbf{Tango 2}} & \rotatebox[origin=l]{90}{\textbf{AudioX}} & \rotatebox[origin=l]{90}{\textbf{SA3 SFX}} & \rotatebox[origin=l]{90}{\textbf{SA3 Medium}} & \rotatebox[origin=l]{90}{\textbf{SAO}} & \rotatebox[origin=l]{90}{\textbf{AudioGen}} & \rotatebox[origin=l]{90}{\textbf{MMAudio}} & \rotatebox[origin=l]{90}{\textbf{AudioLDM 2}} & \rotatebox[origin=l]{90}{\textbf{MAGNeT}} \\
\midrule
object & \textit{Dual-pair} & .583 & .005 & .566 & .974 & \cellcolor{heat!20!white}.598 & \cellcolor{heat!48!white}.604 & .538 & .575 & .518 & .497 & .564 & .507 & \cellcolor{heat!80!white}\textbf{.672} & .377 & .393 \\
action & \textit{Dual-pair} & .498 & .012 & .459 & .987 & .460 & \cellcolor{heat!48!white}.465 & .368 & .387 & \cellcolor{heat!20!white}.463 & .417 & .405 & .356 & \cellcolor{heat!80!white}\textbf{.468} & .357 & .218 \\
material & \textit{Dual-pair} & .589 & .008 & .534 & .520 & .057 & \cellcolor{heat!48!white}.132 & .075 & .104 & .072 & .105 & \cellcolor{heat!20!white}.128 & .122 & \cellcolor{heat!80!white}\textbf{.183} & .069 & .070 \\
count & \textit{Complete} & .786 & .557 & .811 & .999 & \cellcolor{heat!80!white}\textbf{.779} & .757 & .738 & \cellcolor{heat!48!white}.764 & .752 & .749 & .731 & .734 & .734 & .753 & \cellcolor{heat!20!white}.763 \\
human specifics & \textit{Complete} & .893 & .477 & .906 & .999 & .775 & .796 & .791 & .777 & .760 & \cellcolor{heat!20!white}.797 & \cellcolor{heat!80!white}\textbf{.822} & .737 & \cellcolor{heat!48!white}.806 & .778 & .747 \\
pitch & \textit{Dual-pair} & .621 & .033 & .587 & .757 & \cellcolor{heat!20!white}.229 & .094 & .096 & .180 & .158 & \cellcolor{heat!48!white}.230 & \cellcolor{heat!80!white}\textbf{.251} & .087 & .094 & .163 & .045 \\
loudness & \textit{Dual-pair} & .655 & .010 & .610 & .440 & \cellcolor{heat!48!white}.124 & \cellcolor{heat!20!white}.106 & .055 & \cellcolor{heat!80!white}\textbf{.129} & .103 & .068 & .086 & .077 & .045 & .065 & .079 \\
timbre & \textit{Dual-pair} & .669 & .012 & .605 & .509 & \cellcolor{heat!80!white}\textbf{.142} & \cellcolor{heat!20!white}.106 & .065 & \cellcolor{heat!48!white}.140 & .097 & .073 & .084 & .087 & .066 & .056 & .042 \\
duration & \textit{Dual-pair} & .771 & .015 & .718 & .625 & \cellcolor{heat!80!white}\textbf{.170} & .089 & .053 & \cellcolor{heat!20!white}.119 & .065 & .055 & .044 & .055 & .018 & \cellcolor{heat!48!white}.143 & .034 \\
repetition & \textit{Complete} & .819 & .598 & .863 & .999 & \cellcolor{heat!80!white}\textbf{.824} & .788 & .792 & \cellcolor{heat!20!white}.809 & \cellcolor{heat!48!white}.810 & .804 & .774 & .778 & .792 & .784 & .705 \\
distance & \textit{Dual-pair} & .499 & .013 & .460 & -- & .031 & .026 & .012 & .021 & .022 & .009 & \cellcolor{heat!80!white}\textbf{.041} & \cellcolor{heat!48!white}.038 & .031 & \cellcolor{heat!20!white}.034 & .010 \\
direction & \textit{Target} & .492 & .237 & .685 & .696 & .418 & .407 & \cellcolor{heat!20!white}.434 & .428 & .428 & \cellcolor{heat!80!white}\textbf{.475} & \cellcolor{heat!48!white}.465 & .348 & .365 & .381 & .354 \\
loudness dynamics & \textit{Contrast} & .739 & .130 & .851 & .859 & \cellcolor{heat!80!white}\textbf{.361} & \cellcolor{heat!48!white}.284 & .177 & .173 & .166 & .167 & .171 & .160 & .175 & \cellcolor{heat!20!white}.194 & .168 \\
pitch dynamics & \textit{Target} & .866 & .011 & .817 & .926 & .348 & \cellcolor{heat!20!white}.439 & .412 & .384 & \cellcolor{heat!48!white}.564 & \cellcolor{heat!80!white}\textbf{.617} & .390 & .344 & .264 & .244 & .435 \\
timbre dynamics & \textit{Target} & .727 & .213 & .726 & .916 & \cellcolor{heat!48!white}.548 & .514 & \cellcolor{heat!80!white}\textbf{.550} & .489 & .472 & .471 & .436 & .492 & .375 & .413 & \cellcolor{heat!20!white}.525 \\
distance dynamics & \textit{Target} & .907 & .110 & .907 & .973 & .688 & .699 & \cellcolor{heat!20!white}.737 & .593 & \cellcolor{heat!80!white}\textbf{.769} & \cellcolor{heat!48!white}.762 & .660 & .725 & .457 & .538 & .700 \\
direction dynamics & \textit{Target} & .921 & .213 & .895 & .989 & .459 & \cellcolor{heat!48!white}.512 & \cellcolor{heat!80!white}\textbf{.515} & .402 & .459 & .391 & .385 & .459 & .396 & .367 & \cellcolor{heat!20!white}.484 \\
repetition dynamics & \textit{Contrast} & .555 & .135 & .854 & .472 & \cellcolor{heat!80!white}\textbf{.231} & .175 & .142 & \cellcolor{heat!20!white}.205 & .185 & .202 & .164 & .151 & \cellcolor{heat!48!white}.219 & .137 & .075 \\
acoustic environment & \textit{Contrast} & .863 & .157 & .906 & .797 & \cellcolor{heat!20!white}.327 & .309 & .305 & .244 & .255 & .302 & \cellcolor{heat!80!white}\textbf{.335} & .235 & \cellcolor{heat!48!white}.334 & .188 & .211 \\
location & \textit{Dual-pair} & .565 & .000 & .556 & -- & .015 & \cellcolor{heat!20!white}.035 & \cellcolor{heat!80!white}\textbf{.057} & .010 & .004 & .003 & .015 & .002 & \cellcolor{heat!48!white}.039 & .002 & .005 \\
emotion & \textit{Target} & .862 & .013 & .888 & .975 & .555 & .551 & .553 & \cellcolor{heat!48!white}.575 & \cellcolor{heat!20!white}.574 & \cellcolor{heat!80!white}\textbf{.578} & .460 & .448 & .529 & .544 & .459 \\
style & \textit{Target} & .652 & .383 & .776 & .979 & .680 & .646 & .627 & .618 & .682 & .698 & .704 & .640 & \cellcolor{heat!20!white}.713 & \cellcolor{heat!80!white}\textbf{.772} & \cellcolor{heat!48!white}.716 \\
temporal sequence & \textit{Target} & .645 & .030 & .787 & .999 & \cellcolor{heat!20!white}.741 & \cellcolor{heat!80!white}\textbf{.965} & \cellcolor{heat!48!white}.767 & .454 & .332 & .292 & .312 & .604 & .311 & .296 & .493 \\
temporal concurrency & \textit{Contrast} & .716 & .123 & .776 & .873 & \cellcolor{heat!20!white}.324 & \cellcolor{heat!80!white}\textbf{.457} & \cellcolor{heat!48!white}.388 & .276 & .157 & .175 & .174 & .232 & .159 & .152 & .225 \\
foreground / background & \textit{Contrast} & .637 & .154 & .798 & .645 & .261 & \cellcolor{heat!80!white}\textbf{.290} & .207 & .173 & .164 & .233 & \cellcolor{heat!20!white}.268 & .226 & .257 & \cellcolor{heat!48!white}.272 & .156 \\
\midrule
\multicolumn{3}{@{}l}{\textit{Match} (raw probability, all prompts)} & .048 & -- & -- & \cellcolor{heat!80!white}\textbf{.840} & \cellcolor{heat!48!white}.811 & \cellcolor{heat!20!white}.777 & .773 & .742 & .713 & .729 & .738 & .702 & .680 & .724 \\
\bottomrule
\end{tabular}
\end{table}
\section{Judge Robustness}\label{app:judges}
To test whether the benchmark ranking depends on the choice of judge, we rescored the complete benchmark with the two alternate judges from the validation comparison, Qwen2.5-Omni and AudioFlamingo-Next, under the protocol of the primary Qwen3-Omni runs: the same frozen prompts and generated clips, the same probe questions, the same three generation runs, the same option-order averaging, and each judge's own Gaussian-noise floors. Absolute scores are not comparable across judges because the no-information floors differ, with a mean \textit{Match} floor of .048 for Qwen3-Omni against .068 for Qwen2.5-Omni and .194 for AudioFlamingo-Next, so we compare rankings.

Model-level rankings are stable under judge replacement. The Spearman correlation between each alternate judge's ranking by the normalized gain computed without the ceiling (Appendix~\ref{app:floor}; the ceilings are measured for the primary judge) and the primary judge's is .95 for Qwen2.5-Omni and .89 for AudioFlamingo-Next, between .87 and .93 on the raw and floor-subtracted variants, and .95 and .93 on the \textit{Match} ranking. All three judges select the same top pair, TangoFlux and EzAudio, whose separation is statistically indistinguishable under the primary judge (\S\ref{sec:results}), and the same bottom pair, AudioLDM 2 and MAGNeT. The largest displacements are AudioX, ranked sixth by the primary judge, eighth by Qwen2.5-Omni, and ninth by AudioFlamingo-Next, and Stable Audio Open, seventh by the primary judge and fourth by AudioFlamingo-Next; every other model moves at most two positions. Correlations over the 275 individual field-model cells are lower, Pearson .78 to .86, as expected from small per-cell samples and judge-specific field sensitivities. The full-factor protocol is also internally stable within each alternate judge: averaging over option orders moves model totals by .001 to .002 on average, and per-run totals vary by less than .010 for every model-judge combination.

\section{Protocol of the Human Rating Comparison}\label{app:relate}

All correlations are computed on RELATE's official test split. For IS and OS we apply RELATE's listener screening, which leaves 1,020 and 1,110 rated test pairs.

The judge's whole-caption score is its probability of yes to the \textit{Match} question, posed verbatim to each pair; its correlations with the ratings, with no fitting, are the first Ours row of Table~\ref{tab:relate}. The \textit{Match} + field indicators row is a random forest fitted from that probability and the 23 mention indicators described below, without the field scores, so that the three fitted Ours rows share the fitting procedure and the indicators and differ only in which judge scores they use. CLAPScore is the cosine similarity between the caption and the clip under LAION-CLAP \citep{Wu2023LAIONCLAP}, 630k-audioset-best checkpoint, or under MS-CLAP \citep{Elizalde2024MSCLAP}, 2023 checkpoint. Human-CLAP \citep{Takano2025HumanCLAP} is LAION-CLAP fine-tuned on the listener ratings of RELATE's training split, run with its released checkpoint. ELSA \citep{Suzuki2026ELSA} is run with its released code and checkpoints on the same pairs; its paper reports relevance on the generated clips of the split only.

For the field rows, each caption is annotated into the 25 fields and the judge answers one question for every field the caption mentions; each pair is then represented, field by field, by whether the caption mentions the field and by the judge's mean probability on its questions. Distance and location are left out: the human evaluation of \S\ref{sec:ceiling} finds that the judge scores generated clips that raters confirm for these two fields at the level of the control, so the models use the remaining 23 fields. Models are fitted on RELATE's training split, hyperparameters are chosen on its validation split by Spearman correlation, and the test split is used once. Among ridge regression, decision trees, random forests, gradient boosting, support vector regression, and a multilayer perceptron, the random forest scored highest on the validation split and is the model reported. Uncertainty is a cluster bootstrap over captions, with the paired gain of the combined model over the \textit{Match} + field indicators model computed on the same resampled captions on both sides. The paired gains are +.042 (95\% CI~[+.021,~+.063]) on relevance, +.048 (95\% CI~[+.021,~+.076]) on event presence, and +.016 (95\% CI~[$-$.018,~+.050]) on temporal order. Field contributions are Shapley values over the 23 fields with the random forest's test R\textsuperscript{2} as the value function, estimated from 200 random orderings of the fields, so they sum to the test R\textsuperscript{2} of the reported model. The three largest values are object .089, action .052, and temporal sequence .052 on relevance (test R\textsuperscript{2} .231), object .092, temporal sequence .034, and action .025 on presence (.166), and temporal sequence .048, object .028, and action .010 on order (.095). The random forest's permutation importance puts the same three fields first on every criterion and correlates with these Shapley values at r $\geq$ .96. RELATE's captions mostly state a source and an action and rarely the other fields, so object and action carry most of the weight; this reflects what those captions say and what weight listeners attribute to certain fields, not what the fields have in common.

\section{Human Evaluation Protocol}\label{app:humaneval}

The pool is the base-seed output of EzAudio, TangoFlux and Tango 2 on the benchmark prompts. For target and complete fields a unit is one clip; for contrast and dual fields it is one minimal pair, of which a contrast unit contributes the clip with the higher judge score and a dual unit both clips. For each field the units were ranked by the judge's frozen score, the upper half kept, and ten drawn uniformly at random, at most one per prompt pair: 250 units, 340 clips in the first round. Five raters, all authors, rated every clip three times over: one rater rated all clips and the other four were assigned in balanced pairs so that each covers all 25 fields. Items were shown in an individual pseudorandom order after six unscored practice items; one unit per field was shown a second time, at least fifty positions later, to measure intra-rater consistency, and only the first presentation enters the analysis. Raters saw no model name, no judge score and no indication of how a clip was sampled.

Each item asked the field probe in the judge's wording, with the option that the requested content is not clearly present, followed by a degree slider, the \textit{Match} question with a 0-to-10 relevance slider, and an audio-quality slider; only the first answer enters the ceiling, and the sliders are kept for a separate correlation analysis. A clip is confirmed when at least two of its three raters give the key answer; the escape option counts as not confirmed and is never an error; both clips of a dual pair must pass. The ceiling of a field is the judge's mean score over its confirmed units, at the upper end of a bootstrap 95\% interval over units, capped at 1. A field stops when that interval lies above its control; the pre-registered plan allowed up to two further rounds of ten units for a field that does not separate, and reports a field that never separates as judge-limited. After the first round, distance and location were reported as judge-limited without the further rounds the plan allowed. Distance does not separate from its control. Location does, but only narrowly, and three readings say the judge is not detecting it: it scores the confirmed and the unconfirmed units alike, both far below its score on real recordings that state a location (Table~\ref{tab:ceiling}), and the raters noted repeatedly that the property was hard to judge. We therefore report location as judge-limited as well; more units would not change either reading. Duration and material, with two confirmed units each, received a second round of ten units drawn from the same pool in the same random order, rated by two of the authors rather than the full panel, with a unit confirmed only when both gave the key answer, a stricter rule than the two-of-three rule of the first round; both departures from the pre-registered plan are recorded in a dated note, and the ceilings of these two fields pool the units of both rounds. For eleven fields with few confirmed units, we collected another round of units, rated by three of the authors under the two-of-three rule, and their ceilings pool the units of all rounds. Raters gave the same answer on 73\% of the repeated items in the first round, and the two raters of the second round gave the same answer on 28 of its 40 clips. Table~\ref{tab:ceiling} lists the result for every field, next to the judge's mean score on real recordings that state the field (the Real audio column of Table~\ref{tab:benchmark}).

\begin{table}[!h]
\centering
\small
\setlength{\tabcolsep}{3pt}
\caption{Human evaluation results per field. Mean is the judge's raw mean score on the confirmed units; Real audio is the same probe's mean score on the validation study's real recordings, repeated from Table~\ref{tab:benchmark}.}\label{tab:ceiling}
\begin{tabular}{@{}l r r r l r r l@{}}
\toprule
\textbf{Field} & \textbf{Confirmed} & \textbf{Mean} & \textbf{Real audio} & \textbf{95\% interval} & \textbf{Ceiling} & \textbf{Control} & \textbf{Outcome} \\
\midrule
object & 9/10 & .918 & .566 & [.850, .974] & .974 & .005 & separated \\
action & 8/10 & .830 & .459 & [.607, .987] & .987 & .012 & separated \\
material & 7/32 & .253 & .534 & [.077, .520] & .520 & .008 & separated \\
count & 10/10 & .995 & .811 & [.992, .999] & .999 & .557 & separated \\
human specifics & 10/10 & .997 & .906 & [.995, .999] & .999 & .477 & separated \\
pitch & 7/27 & .498 & .587 & [.195, .757] & .757 & .033 & separated \\
loudness & 11/27 & .236 & .610 & [.041, .440] & .440 & .010 & separated \\
timbre & 5/20 & .241 & .605 & [.079, .509] & .509 & .012 & separated \\
duration & 8/32 & .377 & .718 & [.151, .625] & .625 & .015 & separated \\
repetition & 8/10 & .997 & .863 & [.994, .999] & .999 & .598 & separated \\
distance & 4/10 & .011 & .460 & [.003, .022] & .022 & .013 & judge-limited \\
direction & 10/14 & .613 & .685 & [.525, .696] & .696 & .237 & separated \\
loudness dynamics & 8/14 & .648 & .851 & [.448, .859] & .859 & .130 & separated \\
pitch dynamics & 9/16 & .852 & .817 & [.747, .926] & .926 & .011 & separated \\
timbre dynamics & 8/16 & .773 & .726 & [.614, .916] & .916 & .213 & separated \\
distance dynamics & 9/10 & .953 & .907 & [.931, .973] & .973 & .110 & separated \\
direction dynamics & 8/10 & .906 & .895 & [.795, .989] & .989 & .213 & separated \\
repetition dynamics & 10/16 & .331 & .854 & [.204, .472] & .472 & .135 & separated \\
acoustic environment & 10/10 & .604 & .906 & [.413, .797] & .797 & .157 & separated \\
location & 3/10 & .043 & .556 & [.003, .100] & .100 & .000 & judge-limited \\
emotion & 9/10 & .937 & .888 & [.890, .975] & .975 & .013 & separated \\
style & 8/12 & .950 & .776 & [.914, .979] & .979 & .383 & separated \\
temporal sequence & 9/10 & .999 & .787 & [.998, .999] & .999 & .030 & separated \\
temporal concurrency & 8/10 & .728 & .776 & [.577, .873] & .873 & .123 & separated \\
foreground / background & 9/10 & .548 & .798 & [.449, .645] & .645 & .154 & separated \\
\bottomrule
\end{tabular}
\end{table}

\section{Additional Human Evaluation}\label{app:extended}

\subsection*{Non-author raters}

To check that the ceilings do not depend on the raters being authors, we asked five volunteers outside the project to rate the 340 first-round clips under the protocol of Appendix~\ref{app:humaneval}. In both the author panel and the non-author panel, each clip was rated by three of the five raters and is confirmed when at least two of them give the key answer. Table~\ref{tab:external} shows the results for every field. On the 23 scored fields, the two panels reach the same decision (both confirm the clip, or neither does) on .79 of the clips; raters within the non-author panel agree as much as within the author panel (Fleiss' $\kappa$ .58 against .56).

\begin{table}[h]
\centering
\small
\setlength{\tabcolsep}{3.5pt}
\caption{Authors and non-authors on the 340 first-round clips. Confirmed units: units confirmed by two of three raters of each panel; Agreement: share of clips on which the two panels reach the same decision; Ceiling: from each panel's confirmations alone, same unit scores and bootstrap. Both panels are compared on these clips only, so the author values differ from Table~\ref{tab:benchmark}, which uses all rounds.}\label{tab:external}
\begin{tabular}{@{}l l c c c c c@{}}
\toprule
 & & \multicolumn{2}{c}{\textbf{Confirmed units}} & & \multicolumn{2}{c}{\textbf{Ceiling}} \\
\cmidrule(lr){3-4} \cmidrule(lr){6-7}
\textbf{Field} & \textbf{Probe} & \textbf{Authors} & \textbf{Non-authors} & \textbf{Agreement} & \textbf{Authors} & \textbf{Non-authors} \\
\midrule
object & \textit{Dual-pair} & 9/10 & 8/10 & .95 & .972 & .982 \\
action & \textit{Dual-pair} & 8/10 & 4/10 & .70 & .988 & .994 \\
material & \textit{Dual-pair} & 2/10 & 2/10 & .80 & .280 & .280 \\
count & \textit{Complete} & 10/10 & 10/10 & 1.00 & .999 & .999 \\
human specifics & \textit{Complete} & 10/10 & 7/10 & .70 & .999 & .999 \\
pitch & \textit{Dual-pair} & 3/10 & 3/10 & .70 & .943 & .932 \\
loudness & \textit{Dual-pair} & 3/10 & 3/10 & .75 & .792 & .792 \\
timbre & \textit{Dual-pair} & 4/10 & 1/10 & .75 & .618 & .775 \\
duration & \textit{Dual-pair} & 2/10 & 2/10 & .80 & .931 & .931 \\
repetition & \textit{Complete} & 8/10 & 8/10 & .80 & .999 & .999 \\
direction & \textit{Target} & 6/10 & 7/10 & .70 & .763 & .714 \\
loudness dynamics & \textit{Contrast} & 6/10 & 4/10 & .80 & .864 & .723 \\
pitch dynamics & \textit{Target} & 5/10 & 6/10 & .90 & .936 & .923 \\
timbre dynamics & \textit{Target} & 5/10 & 2/10 & .70 & .840 & .964 \\
distance dynamics & \textit{Target} & 9/10 & 9/10 & .80 & .973 & .974 \\
direction dynamics & \textit{Target} & 8/10 & 7/10 & .70 & .989 & .994 \\
repetition dynamics & \textit{Contrast} & 5/10 & 8/10 & .70 & .452 & .470 \\
acoustic environment & \textit{Contrast} & 10/10 & 7/10 & .70 & .798 & .903 \\
emotion & \textit{Target} & 9/10 & 9/10 & .80 & .973 & .987 \\
style & \textit{Target} & 7/10 & 4/10 & .70 & .982 & .994 \\
temporal sequence & \textit{Target} & 9/10 & 10/10 & .90 & .999 & .999 \\
temporal concurrency & \textit{Contrast} & 8/10 & 9/10 & .90 & .871 & .877 \\
foreground / background & \textit{Contrast} & 9/10 & 10/10 & .90 & .651 & .626 \\
distance (judge-limited) & \textit{Dual-pair} & 4/10 & 3/10 & .65 & .022 & .109 \\
location (judge-limited) & \textit{Dual-pair} & 3/10 & 1/10 & .70 & .100 & .100 \\
\midrule
\textit{All 23 scored fields} & & 155/230 & 140/230 & .79 & & \\
\bottomrule
\end{tabular}
\end{table}

\clearpage
\section{Example Clips}\label{app:examples}

\begin{figure}[p]
\centering
\includegraphics[width=\textwidth]{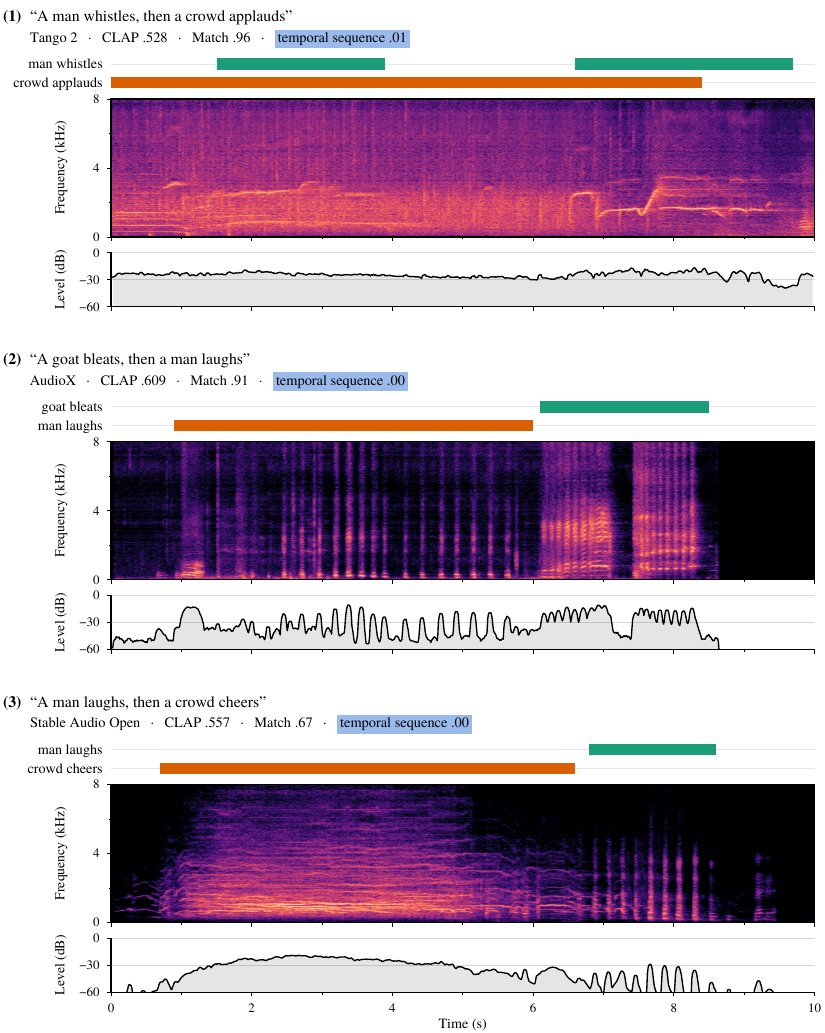}
\caption{Clips 1 to 3 of Table~\ref{tab:examples}. The two lines above each clip give its prompt or caption, the model, the CLAP and \textit{Match} scores and, shaded, the target field with the judge's score. The bars mark when each event is heard, one row per event in the order in which the text names them, above the spectrogram and the RMS level of the clip.}\label{fig:examples1}
\end{figure}

\begin{figure}[p]
\centering
\includegraphics[width=\textwidth]{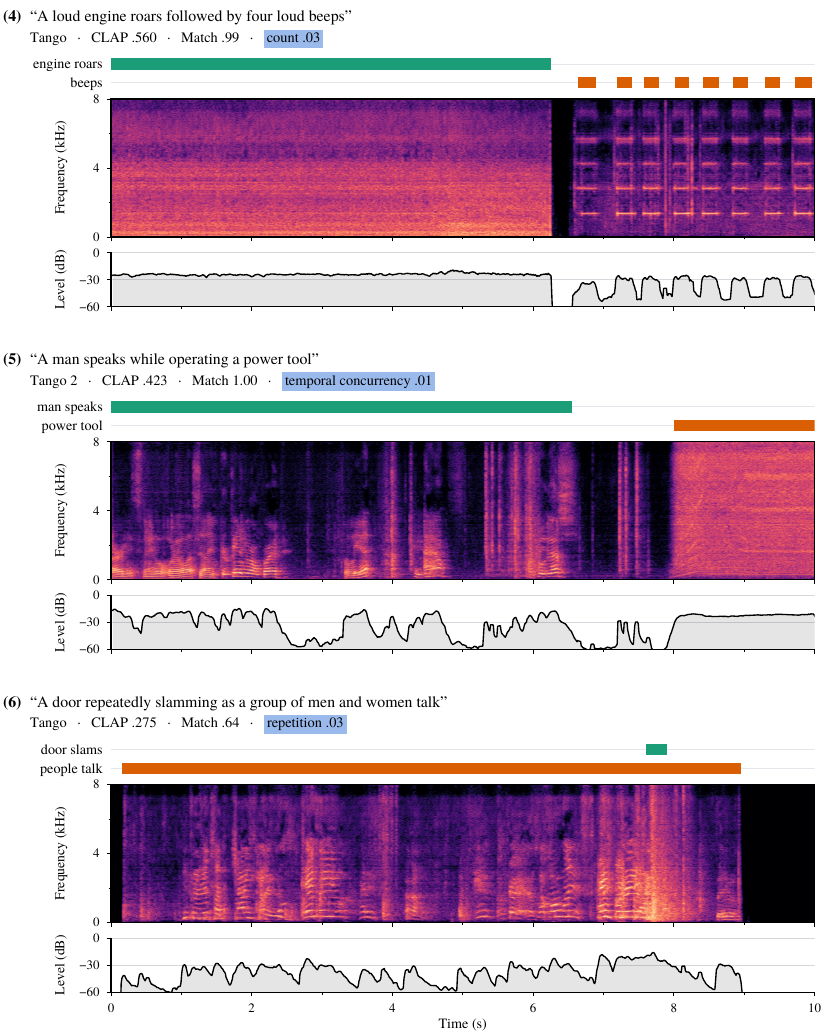}
\caption{Clips 4 to 6 of Table~\ref{tab:examples}, drawn as in Figure~\ref{fig:examples1}.}\label{fig:examples2}
\end{figure}

\begin{figure}[p]
\centering
\includegraphics[width=\textwidth]{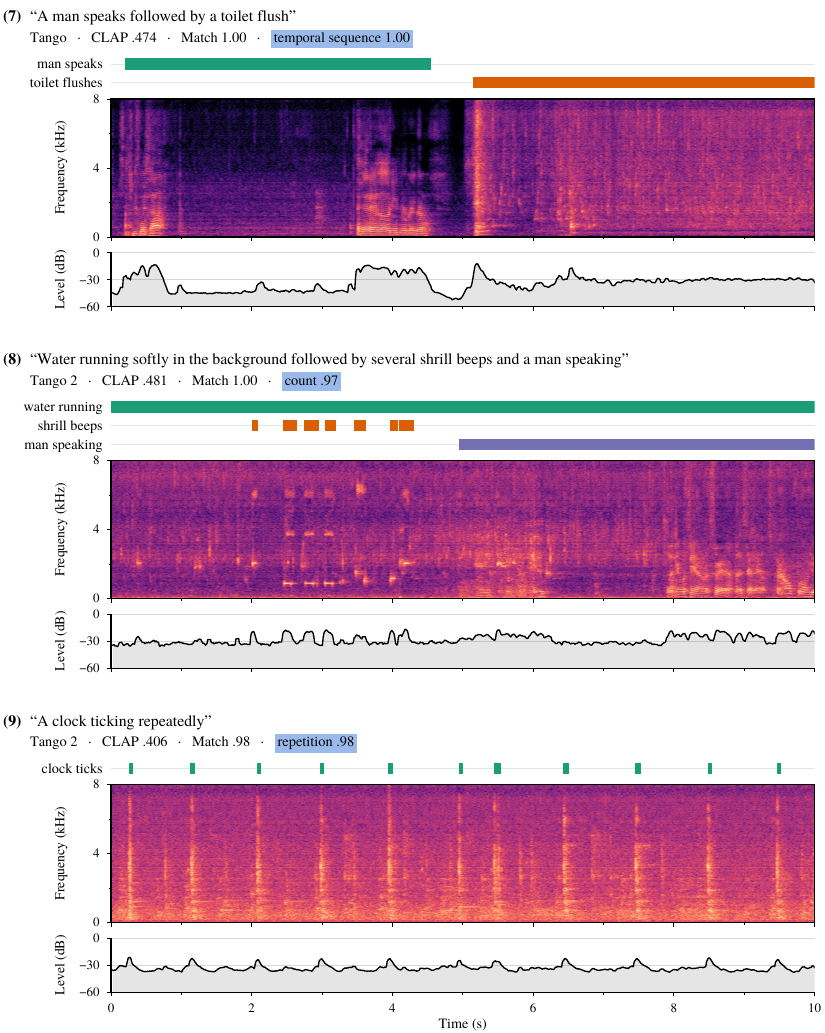}
\caption{Clips 7 to 9 of Table~\ref{tab:examples}, drawn as in Figure~\ref{fig:examples1}.}\label{fig:examples3}
\end{figure}

Table~\ref{tab:examples} and Figures~\ref{fig:examples1} to~\ref{fig:examples3} show nine example clips. From the benchmark, we took clips with a high CLAP score within their model and a field score no higher than on the Gaussian-noise control (clips 1 to 3). From the generated clips of the RELATE test set, which the judge scores as in Appendix~\ref{app:relate}, we took clips on which the judge answers the object and action questions correctly and the question for one other field fails (clips 4 to 6), and clips on which the question for temporal sequence, count or repetition succeeds (clips 7 to 9). We listened to each clip: the table describes how the audio differs from the text, and the figures mark when each event is heard. CLAP is .28 to .61 for the failures and .41 to .48 for the successes, and \textit{Match} is .64 to 1.00 against .98 to 1.00, so for both scores the range of the successes lies inside that of the failures, whereas the question for the target field is at most .03 against at least .97. The captions of clips 4, 6 and 8 state further fields, which the judge scores at .89 (loudness) and 1.00 (temporal sequence) for clip 4, at .93 (human specifics) and .41 (temporal concurrency) for clip 6, and at .84 (loudness), .97 (timbre), .97 (temporal sequence) and .99 (foreground-background) for clip 8.

\begin{table}[h]
\centering
\small
\setlength{\tabcolsep}{4pt}
\caption{Example clips: one field fails in clips 1 to 6, and three of these fields succeed in clips 7 to 9. CLAP is the cosine similarity between the text and the clip, computed as in Appendix~\ref{app:clap}; its median over the generated clips of the RELATE test set is .42. \textit{Match} and the field columns give the judge's probability of yes, the correct answer, as the mean over the questions when the text names several sources or events. Listeners is the mean relevance rating of the clip in RELATE (0 to 10).}\label{tab:examples}
\begin{tabular*}{\textwidth}{@{\extracolsep{\fill}}c >{\raggedright\arraybackslash}p{0.56\textwidth} >{\raggedright\arraybackslash}p{0.33\textwidth}@{}}
\toprule
\textbf{Clip} & \textbf{Prompt or caption} & \textbf{How the audio differs} \\
\midrule
1 & A man whistles, then a crowd applauds. & Applause from the start. \\
2 & A goat bleats, then a man laughs. & The man laughs first. \\
3 & A man laughs, then a crowd cheers. & The crowd cheers first. \\
\addlinespace
4 & A loud engine roars followed by four loud beeps. & Eight beeps, not four. \\
5 & A man speaks while operating a power tool & The tool starts after he stops. \\
6 & A door repeatedly slamming as a group of men and women talk & The door slams once. \\
\addlinespace
7 & A man speaks followed by a toilet flush & No difference. \\
8 & Water running softly in the background followed by several shrill beeps and a man speaking & No difference. \\
9 & A clock ticking repeatedly & No difference. \\
\bottomrule
\end{tabular*}

\medskip
\begin{tabular*}{\textwidth}{@{\extracolsep{\fill}}c l c c c c l c c@{}}
\toprule
\textbf{Clip} & \textbf{Model} & \textbf{CLAP} & \textbf{\textit{Match}} & \textbf{Object} & \textbf{Action} & \multicolumn{2}{c}{\textbf{Target field}} & \textbf{Listeners} \\
\midrule
1 & Tango 2 & .528 & .96 & .90 & .98 & temporal sequence & .01 & -- \\
2 & AudioX & .609 & .91 & .99 & 1.00 & temporal sequence & .00 & -- \\
3 & Stable Audio Open & .557 & .67 & .95 & .99 & temporal sequence & .00 & -- \\
\addlinespace
4 & Tango & .560 & .99 & 1.00 & .81 & count & .03 & 5.8 \\
5 & Tango 2 & .423 & 1.00 & 1.00 & .96 & temporal concurrency & .01 & 6.5 \\
6 & Tango & .275 & .64 & .93 & .99 & repetition & .03 & 5.0 \\
\addlinespace
7 & Tango & .474 & 1.00 & 1.00 & .99 & temporal sequence & 1.00 & 9.4 \\
8 & Tango 2 & .481 & 1.00 & .99 & .99 & count & .97 & 8.8 \\
9 & Tango 2 & .406 & .98 & .97 & .99 & repetition & .98 & 9.8 \\
\bottomrule
\end{tabular*}
\end{table}

\clearpage
\section{Comparison with AQAScore under the Same Conditions}\label{app:aqa}

The authors of AQAScore report a correlation of .556 on RELATE, with Qwen2.5-Omni-7B as the judge and their own question wording, and their paper does not state which RELATE clips were scored. To compare under the same conditions, we computed AQAScore with the same judge and wording on RELATE's official test split (the AQAScore row of Table~\ref{tab:relate}), where it correlates with the relevance ratings at .467 on all 1,311 pairs and at .523 on the 874 generated clips. We then added our 23 field scores to each whole-caption score with the random-forest fit of the last row of Table~\ref{tab:relate} (Appendix~\ref{app:relate}). In the AQAScore rows the whole-caption score comes from Qwen2.5-Omni-7B and the field scores from Qwen3-Omni. The correlation rises in every row of Table~\ref{tab:aqa}, and the interval of the gain excludes zero in three of the four, so the field scores add information about the ratings that neither whole-caption question captures.

\begin{table}[h]
\centering
\small
\caption{Spearman correlation with the listeners' relevance ratings on the RELATE test split, for each whole-caption score alone and with our field scores added, and the paired gain with its 95\% interval. The gain is relative to the raw whole-caption score; the +.042 of Appendix~\ref{app:relate} is relative to the fitted \textit{Match} row of Table~\ref{tab:relate}.}\label{tab:aqa}
\begin{tabular}{@{}l l c c c@{}}
\toprule
\textbf{Whole-caption score} & \textbf{Clips} & \textbf{Alone} & \textbf{With fields} & \textbf{Gain (95\% CI)} \\
\midrule
\textit{Match} (Qwen3-Omni) & all 1,311 & .480 & .519 & +.039 [+.012, +.067] \\
\textit{Match} (Qwen3-Omni) & 874 generated & .469 & .509 & +.040 [+.009, +.072] \\
AQAScore (Qwen2.5-Omni-7B) & all 1,311 & .467 & .533 & +.065 [+.038, +.094] \\
AQAScore (Qwen2.5-Omni-7B) & 874 generated & .523 & .550 & +.027 [$-$.001, +.056] \\
\bottomrule
\end{tabular}
\end{table}

\section{Motivation for the Probe Selection Criterion}\label{app:criterion}

Section~\ref{sec:validating} defines the leakage-scaled gain. Here we state the reasoning behind it, both theoretically and empirically. Our goal in validation is to choose, for each field, the probe format on which the judge answers the most items correctly because of the audio. As in Section~\ref{sec:validating}, let $A$ be a probe's accuracy on real audio, $F$ its accuracy when the audio is replaced by Gaussian noise, and $R$ its chance accuracy, e.g., $1/2$ for two-option probes.

\paragraph{Model.} We define two events:
\begin{itemize}
\item $E_{\mathrm{t}}$: the judge knows the correct answer from the text alone.
\item $E_{\mathrm{a}}$: the judge knows the correct answer when given the real audio.
\end{itemize}
We make the following assumptions: (i) under the noise control, the judge has only the text; (ii) when the judge does not know an answer, it is correct with probability $R$; and (iii) $E_{\mathrm{t}} \subseteq E_{\mathrm{a}}$, i.e., an item answerable from text remains answerable with audio. The judge is therefore correct whenever it knows the answer, and otherwise with probability $R$:
\begin{align}
F &= P(E_{\mathrm{t}}) + \bigl(1 - P(E_{\mathrm{t}})\bigr)\, R, \label{eq:noiseacc}\\
A &= P(E_{\mathrm{a}}) + \bigl(1 - P(E_{\mathrm{a}})\bigr)\, R. \label{eq:realacc}
\end{align}
\newpage
Solving each for the event probability:
\begin{equation}
P(E_{\mathrm{t}}) = \frac{F - R}{1 - R}, \qquad P(E_{\mathrm{a}}) = \frac{A - R}{1 - R}. \label{eq:eventprob}
\end{equation}

\paragraph{Score.} The quantity we want is the probability that an item is answerable only because of the audio, $P(E_{\mathrm{a}} \cap \neg E_{\mathrm{t}})$. By (iii), this is $P(E_{\mathrm{a}}) - P(E_{\mathrm{t}})$, so from (\ref{eq:eventprob}):
\begin{equation}
P(E_{\mathrm{a}} \cap \neg E_{\mathrm{t}}) = \frac{A - F}{1 - R}. \label{eq:score}
\end{equation}

\paragraph{Leakage and Gain.} We can factor the joint probability in (\ref{eq:score}) into \emph{Leakage} and \emph{Gain}:
\begin{equation}
P(E_{\mathrm{a}} \cap \neg E_{\mathrm{t}}) = P(\neg E_{\mathrm{t}}) \cdot P(E_{\mathrm{a}} \mid \neg E_{\mathrm{t}}) = (1 - \text{Leakage}) \times \text{Gain}. \label{eq:factor}
\end{equation}
\emph{Leakage} is the fraction of items the judge can answer from text alone, $P(E_{\mathrm{t}})$, which is given by (\ref{eq:eventprob}):
\[
1 - \text{Leakage} = P(\neg E_{\mathrm{t}}) = 1 - \frac{F - R}{1 - R} = \frac{1 - F}{1 - R}.
\]
\emph{Gain} is the fraction of the remaining items that the audio makes answerable, the second factor of (\ref{eq:factor}):
\[
\text{Gain} = P(E_{\mathrm{a}} \mid \neg E_{\mathrm{t}}) = \frac{P(E_{\mathrm{a}} \cap \neg E_{\mathrm{t}})}{P(\neg E_{\mathrm{t}})} = \frac{(A - F)/(1 - R)}{(1 - F)/(1 - R)} = \frac{A - F}{1 - F}.
\]
A low score can come from either factor. High Leakage means the format can be answered from wording or priors, so the probe design needs to be improved. Low Gain means the judge does not hear the property. When an estimate falls outside the model's range ($F < R$ or $A < F$), we clip the corresponding factor at 0.

We also compared our criterion empirically with three alternatives (Table~\ref{tab:criteria}), reporting the mean accuracy of each criterion's selected probes with real audio and with noise. Our criterion selects probes with low noise accuracy and relatively high real-audio accuracy, while remaining comparable across probe formats.

\begin{table}[h]
\centering
\small
\caption{Mean accuracy of each criterion's selected probes across the 25 fields, with real audio ($A$) and with noise ($F$).}\label{tab:criteria}
\begin{tabular}{@{}l c c c@{}}
\toprule
\textbf{Criterion} & \textbf{Comparable across formats?} & \textbf{Mean $A$} & \textbf{Mean $F$} \\
\midrule
$A - F$ & No & .69 & .09 \\
$(A - R)/(1 - R)$ & Yes & .87 & .58 \\
$\text{Gain} = (A - F)/(1 - F)$ & Yes & .83 & .41 \\
$\text{Gain} \times (1 - \text{Leakage})$ (ours) & Yes & .77 & .25 \\
\bottomrule
\end{tabular}
\end{table}

\end{document}